\documentclass[aps,prd,reprint,groupedaddress,nofootinbib,floatfix,longbibliography]{revtex4-2}
\usepackage{amsmath,amssymb,graphicx,booktabs}
\newcommand{\tablehead}[1]{#1}
\newcommand{\tabletop}{\hline\hline\addlinespace[2pt]}
\newcommand{\tablebottom}{\addlinespace[2pt]\hline\hline}
\usepackage[hidelinks]{hyperref}
\newcommand{\hu}{\ensuremath{\mathrm{km\,s^{-1}\,Mpc^{-1}}}}

\newcommand{\ExtinctionTitle}{Can residual extinction explain the SH0ES\textendash Planck discrepancy?}
\newcommand{\vTenRecoveryRange}{0.67\text{--}1.05}
\newcommand{\vThirteenDiskCoverScale}{1.818}
\hypersetup{pdftitle={\ExtinctionTitle},
  pdfauthor={Yuhao Mu, Zhuang Miao, Zhihuan Zhou, Hongchao Zhang}}

\begin{document}
\title{\ExtinctionTitle}
\author{Yuhao Mu}
\author{Zhuang Miao}
\author{Zhihuan Zhou}
\email[Contact author: ]{zhihuanzhou1@163.com}
\affiliation{School of Engineering, Xi'an International University,
Xi'an 710077, People's Republic of China}
\author{Hongchao Zhang}
\affiliation{Department of Physics, Liaoning Normal University,
Dalian 116029, People's Republic of China}
\date{December 30, 2026}

\begin{abstract}
\hyphenpenalty=2200\relax
We test whether residual extinction can explain the historical
discrepancy between the Planck and SH0ES estimates of the Hubble
constant \(H_0\), \(67.4\) and \(73.0\,\hu\), respectively. Dust can
bias \(H_0\) high if calibrating Type Ia supernovae suffer more
residual extinction than Hubble-flow supernovae. Using simulations
of the Pantheon+ and SH0ES distance ladder, we investigate whether
differences in host environment can produce the required bias.
Compact clouds of large dust grains can dim individual supernovae
with little reddening and no detectable light echo. However, most
Hubble-flow supernovae occupy environments similar to those of the
calibrators, so their dimming largely cancels the calibration bias.
Hubble-flow supernovae in these environments are, on average,
only slightly fainter than those elsewhere. With our reference model for
ordinary dust, a bias of 0.080~mag remains for clouds to explain.
Cloud models that produce this shift overpredict either the
brightness contrast or the scatter in standardized calibrator
magnitudes. Models satisfying both constraints and the light-echo
limits contribute at most 0.015~mag on average. Including ordinary
dust gives an equivalent \(H_0\) of \(70.8\,\hu\). Approaching
the SH0ES value requires a higher extinction-to-reddening ratio
for calibrators alone. None of the host properties we examined
can account for this difference.
\setlength{\baselineskip}{12.75pt}\endgraf
\end{abstract}
\maketitle
\section{Introduction}
\label{sec:intro}

If we overlook dust in front of a supernova of known luminosity, we
overestimate its distance. Yet dust obscuring a nearby Type Ia
supernova can lead us to underestimate distances in the Hubble flow.
We calibrate the luminosity of Type Ia supernovae using Cepheid
distances to nearby galaxies \cite{riess2022}. Uncorrected
extinction toward the calibrators lowers our estimate of their
luminosity. For a Hubble-flow supernova of a given apparent
brightness, a lower calibrated luminosity implies a shorter
distance. At fixed redshift, we therefore infer a higher Hubble
constant \(H_0\). Overlooking extinction toward Cepheids
in the calibrator hosts or toward Hubble-flow supernovae
lowers the inferred \(H_0\)
\cite{mortsell2022,broutriess2024}.

In a flat \(\Lambda\)CDM cosmology, the Planck team inferred
\(H_0=67.4\pm\nobreak 0.5\,\hu\) \cite{planck2020}. The Supernovae and
\(H_0\) for the Equation of State (SH0ES) team measured
\(73.04\pm\nobreak 1.04\,\hu\) locally \cite{riess2022}. A net bias of
0.175~mag in the distance ladder would account for this
historical discrepancy. With the Pantheon+ and SH0ES ladder
\cite{scolnic2022,brout2022,riess2022,pantheonrelease} we test two ways in
which calibrators could suffer greater residual extinction.
They may occur more often in dusty environments or suffer
more extinction than Hubble-flow supernovae in similar hosts.

In the first case, supernovae in dusty environments should remain
fainter in both samples after the usual corrections for light-curve
width and color \cite{phillips1993,riess1996,tripp1998,guy2007}.
Dimming in the Hubble flow partly cancels the calibration bias. If the fractions of dusty hosts are
similar, explaining the discrepancy requires Hubble-flow
supernovae in dusty hosts to be much fainter than the rest.
We measure this brightness contrast at fixed redshift, where
the common distance modulus cancels. The comparison is
independent of Cepheid distances and \(H_0\).
Standardized brightness varies with host stellar mass
\cite{kelly2010,sullivan2010,ztfstep2025} and local star formation
\cite{rigault2015local,jones2018local,rigault2020}. The effect
on \(H_0\) depends on sample selection
\cite{jones2015,martins2026}. In the Dark Energy
Survey, the brightness difference between supernovae in high- and
low-mass hosts is smaller in the outer regions of galaxies
\cite{toy2025radius}. These environmental trends can arise from
differences in dust extinction, intrinsic supernova luminosity, or
both \cite{ginolin2025,bayesnztf2026,murakamiscolnic2025}.
Simulations show that assuming the same reddening distribution
for all host types can bias relative distances
\cite{hallgren2026reddening}. We
therefore test each dust model by comparing the predicted and
observed Hubble-flow contrasts for the same host environments.

Supernova colors help us test the second possibility.
At fixed optical color, intrinsically bluer supernovae have
undergone more reddening \cite{mandel2017,brout2021,mandel2022,popovic2023}.
If calibrators suffer more extinction on average at that
color, a correction inferred from Hubble-flow supernovae
leaves them systematically too faint. This can happen if
calibrators are intrinsically bluer or if their dust causes
more extinction per unit reddening. Wojtak and
Hjorth found a steeper color correction for calibrators than for
Hubble-flow supernovae \cite{wojtak2022}. They inferred lower values
of \(H_0\) by changing the calibrator dust model \cite{wojtak2024}
or by modeling two populations with different light-curve widths~\cite{wojtak2025}. Gall \textit{et al.}~\cite{gall2026blue} also found
a lower \(H_0\) when they restricted both samples to blue supernovae.
Background galaxies provide an independent probe of the dust.
Those seen through NGC~5584, the host of SN~2007af,
indicate a Milky Way--like extinction law \cite{murakami2026ngc5584}.
We use optical and near-infrared colors
\cite{amanullah2015,thorp2022,ward2023} to compare extinction
laws along calibrator and Hubble-flow sightlines.
Color tests can miss dust that dims several bands almost equally.
Large grains like those inferred in dense Galactic clouds
\cite{pagani2010coreshine,dartois2024grain} can produce such
near-gray extinction in the optical
\cite{aguirre1999,weingartner2001,draine2003,siebenmorgen2025gray}. A compact cloud can
also escape detection because light echoes observed months after
maximum probe dust away from the direct sightline
\cite{patat2005,wang2008echo,echopaper,yang2017echo}.

We first estimate the bias from ordinary dust
(Sec.~\ref{sec:ladder}). In Sec.~\ref{sec:echo} we examine how compact clouds can dim
supernovae while leaving little trace in optical colors or
light echoes. We ask how often this must occur to explain
the remaining bias and how much scatter it would produce
among calibrators. We test cloud distributions in host
disks against Cepheid distances and light echoes
(Sec.~\ref{sec:spatial}). In Sec.~\ref{sec:flow} we use
supernova brightnesses and colors to test both the cloud
distribution and the extinction law. Section~\ref{sec:discussion} summarizes our conclusions.

\section{The extinction required by the distance ladder}
\label{sec:ladder}

\subsection{Two sources of differential extinction}
\label{sec:bias}

If Cepheid distances are unaffected, equal residual dimming
of the two samples after standardization leaves \(H_0\)
unchanged. To raise \(H_0\), dust must dim calibrators more
than Hubble-flow supernovae. The difference must exceed any
increase in the Cepheid distance moduli.

Let \(a_{\rm C}\) and \(a_{\rm F}\) denote the mean dimming after
standardization in the calibrator and Hubble-flow samples,
respectively, and \(a_\mu\) the increase in Cepheid distance
moduli. For uniform shifts within each sample, the change
in \(5\log_{10}H_0\) in magnitudes is
\begin{equation}
 \delta(5\log_{10}H_0)=a_{\rm C}-a_\mu-a_{\rm F}.
 \label{eq:ideal_sign}
\end{equation}
Reconciling the historical central values requires a bias of
\(b_{\rm ref}=5\log_{10}(73.04/67.4)=0.1745\)~mag. The combined
uncertainty from the two measurements is 0.035~mag.

Suppose a cut on host properties selects all
calibrators and a fraction \(p_{\rm F}\) of Hubble-flow supernovae.
The mean residual dimming is \(a_{\rm F,in}\) for Hubble-flow
supernovae that meet the cut and \(a_{\rm F,out}\) for those
that do not.
The contrast \(\Delta m_{\rm F}=a_{\rm F,in}-a_{\rm F,out}\) is
positive if the selected supernovae are fainter.

For fixed samples with equal weights,
\(a_{\rm F}=p_{\rm F}a_{\rm F,in}+(1-p_{\rm F})a_{\rm F,out}\).
We define the dust bias \(\Delta b_{\rm dust}\) relative to a
baseline in which the correction matches the dust population. Substituting for \(a_{\rm F}\)
in Eq.~\eqref{eq:ideal_sign} gives
\begin{equation}
 \Delta b_{\rm dust} =
 (1-p_{\rm F})\,\Delta m_{\rm F}
 +(a_{\rm C}-a_{\rm F,in})-a_\mu .
 \label{eq:environment_bias}
\end{equation}

The first term arises when calibrators occur more often in dusty
environments \cite{rigault2015local,jones2018local}. The second
compares the mean dimming of the two samples in those same
environments.

We use cuts on galactocentric radius, disk inclination, and host
color to identify environments like those of the calibrators
(Secs.~\ref{sec:rates} and~\ref{sec:host_geometry}). In Pantheon+, about three quarters
of the Hubble-flow supernovae with measured host geometry lie in
such environments. At fixed redshift, these supernovae are only
\(0.025\pm\nobreak 0.020\)~mag fainter after standardization than those elsewhere
(Sec.~\ref{sec:contrast}).

The measured contrast can include intrinsic luminosity differences
\cite{bayesnztf2026}. Suppose supernovae that meet
the host cuts are fainter by \(\Delta m\) after standardization
in both samples. More generally, let \(p_{\rm C}\) be the
fraction of calibrators that meet the cuts. For fixed samples and equal
weights, the mean magnitudes shift by \(p_{\rm C}\Delta m\)
and \(p_{\rm F}\Delta m\). The net bias is then
\((p_{\rm C}-p_{\rm F})\Delta m\). Any intrinsic
brightening that partly offsets extinction in both samples
also reduces the bias.

To gauge the size of this effect, we apply a common
\mbox{0.025-mag} dimming to supernovae that meet the cuts on
either rung. With the sample fixed, refitting the ladder
gives a bias of just 0.007~mag
(Appendix~\ref{app:replay}). Dust can also change which
supernovae enter the fit. We start with all 42 calibrators
and 238 Hubble-flow supernovae. We apply the same extinction
to every observation of a given event, repeat the available
cuts, and refit the ladder with the published covariance.

How much of the bias comes from ordinary dust, and how much
can compact clouds add? We fit each catalog three times with
the same initial sample, noise, and observing conditions.
In the first fit, the correction matches the dust population.
This gives the bias \(b_0\) from selection and fitting. In
the second fit, we change the ordinary dust population but
keep the correction fixed. The bias shifts by
\(\Delta b_{\rm ord}\). In the third fit, we add clouds and
measure the additional shift \(\Delta b_{\rm cl}\). Let \(\widehat H_0\) denote the fitted
Hubble constant and \(H_{0,\rm true}\) its input value.
The total bias \(b=5\log_{10}(\widehat H_0/H_{0,\rm true})\)
is then
\begin{equation}
 b=b_0+\Delta b_{\rm dust},\qquad
 \Delta b_{\rm dust}=\Delta b_{\rm ord}+\Delta b_{\rm cl}.
 \label{eq:paired_bias}
\end{equation}
We compare \(\Delta b_{\rm dust}\) with \(b_{\rm ref}\). For a mean dust bias \(d\)
in magnitudes and an input \(H_0\) equal to the Planck
central value, the equivalent Hubble constant is
\begin{equation}
 H_{0,\rm eq}=(67.4\,\hu)\,10^{d/5}.
 \label{eq:h0_scale}
\end{equation}
To compare cloud models, we hold \(\Delta b_{\rm ord}\)
fixed at its reference value. For a paired estimate of the total
dust bias, we add the two contributions in each catalog
before averaging or counting how often the sum reaches
\(b_{\rm ref}\). The mean ordinary dust contribution varies
slightly between sets of catalogs.

\subsection{A mismatch between two dust models}

The usual standardization of Type Ia supernovae accounts for the
dependence of luminosity on light-curve width and color
\cite{phillips1993,riess1996,tripp1998,guy2007}. At a given observed
color, the extinction we infer depends on the distributions of
intrinsic color and reddening in the host population
\mbox{\cite{mandel2022,popovic2023,popovic2024,desdust2025,karchev2026cigars}}.

Dust adds \(A_B\) and \(A_V\) magnitudes of extinction
in the \(B\) and \(V\) bands, respectively. The reddening
is \mbox{\(E(B-V)=A_B-A_V\)}, so the \(B\)-band
extinction per unit reddening is \(R_B=A_B/E(B-V)\).
The model of Wojtak and Hjorth (WH) centers the calibrator
\(R_B\) distribution on 4.3 in both host mass bins. The model of Popovic \textit{et al.} (P23) centers the
distribution on 3.14 above \(10^{10}M_\odot\) and on 4.03
at lower stellar masses
\cite{wojtak2024,popovic2023}. The difference is therefore
largest in massive hosts. WH also uses a narrower \(R_B\)
distribution and changes the shape of the reddening
distribution while preserving its mean in each mass bin
(Appendix~\ref{app:replay}).

\begin{table}[t]
 \caption{\label{tab:ordinary}Mean \(H_0\) in \(\hu\) for an input value
of 67.4. We compare the models of Popovic \textit{et al.} (P23)
and Wojtak and Hjorth (WH). Rows specify the calibrator
population and columns the correction. We use P23 to
simulate and correct Hubble-flow supernovae.
Each mean is based on 4096 paired catalogs. We apply only
the optical color cut.}
\centering\small
\setlength{\tabcolsep}{1.5pt}
\renewcommand{\arraystretch}{1.06}
\begin{tabular*}{\linewidth}{@{\extracolsep{\fill}}lcc@{}}
\tabletop
 & \multicolumn{2}{c}{\tablehead{Mean \(H_0\) (\hu)}} \\
\cmidrule(lr){2-3}
\tablehead{Calibrator model} & \tablehead{P23 correction} & \tablehead{WH correction} \\
\midrule
P23 & 67.40 & 64.59 \\
 WH  & 70.38 & 67.39 \\
\tablebottom
\end{tabular*}
\end{table}

With only the optical color cut, both models recover the input
\(H_0\) when the correction matches the population
(Table~\ref{tab:ordinary}). Correcting WH calibrators with P23
leaves them too faint and raises the inferred \(H_0\) to
\(70.38\,\hu\).
In the color correction we first change the \(R_B\)
distribution and then the reddening distribution. We repeat
the calculation in reverse order. The shifts average
0.073~mag for \(R_B\) and 0.021~mag for reddening. Reversing the mismatch makes
the calibrators appear too luminous and lowers the inferred
\(H_0\) to \(64.59\,\hu\). Applying WH to the data also lowers \(H_0\)
\cite{wojtak2024}.

In our reference model the calibrators follow WH and the
Hubble-flow supernovae follow P23, even in similar hosts. We correct both samples with P23. After all available cuts,
this mismatch adds 0.095~mag to the bias on average over
4096 paired catalogs.
This corresponds to \(H_{0,\rm eq}=70.4\,\hu\), leaving
\(0.080\pm\nobreak 0.035\)~mag for clouds to explain. The uncertainty
comes from the two historical measurements alone.

If the same dust law applies in similar hosts, much of
the bias should cancel. In 8192 new pairs of cloud-free catalogs,
the mean bias is 0.093~mag when only calibrators follow WH.
Extending WH to Hubble-flow supernovae that meet the host
cuts of Sec.~\ref{sec:bias} reduces the bias to 0.029~mag.
This shared law predicts a mean brightness contrast of
0.091~mag, compared with 0.016~mag observed for the same
supernovae. The central 95\% interval for the predicted
minus observed contrast is \([0.008,0.144]\)~mag.

Near-infrared photometry constrains supernova distances
\cite{dhawan2018,burns2018,galbany2023,dhawan2023,uddin2024}
and helps separate reddening from intrinsic color
\cite{amanullah2015,thorp2022,thorp2024raisin,ward2023}.
At fixed optical color, light-curve shape, and host mass,
WH and P23 predict different colors \(B-J\) and \(B-H\),
where \(J\) and \(H\) are near-infrared bands.
The Carnegie Supernova Project (CSP) data favor P23 if both
samples share the same intrinsic color relation. Allowing
intrinsic colors to differ weakens this preference
(Sec.~\ref{sec:stronger}).

With the reference mismatch, clouds must still account
for 0.080~mag. At fixed sample and weights, a common
dimming of all supernovae that meet the host cuts would
have to reach 0.29~mag, more than ten times the measured
contrast. In practice, only some sightlines may cross
clouds, and the faintest supernovae may drop out. We therefore track both the distance
fit and the contrast among the surviving supernovae.

\section{Extinction by compact clouds}
\label{sec:echo}

\subsection{Supernova colors and light echoes}

\begin{figure}[tb]
\centering
\includegraphics[width=\linewidth]{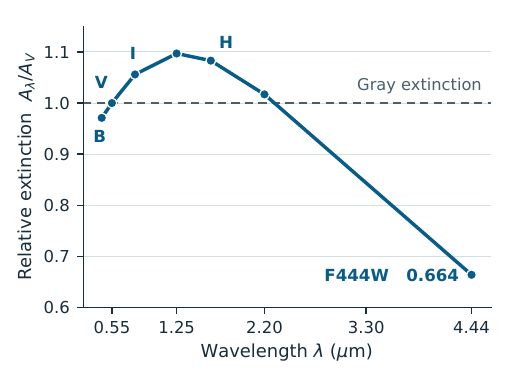}
\caption{\label{fig:extinction_curve}Extinction curve of the adopted grain mixture,
normalized at \(0.55\,\mu\mathrm{m}\). Points show monochromatic
extinctions at the indicated wavelengths. We mark the approximate
centers of \(B\), \(V\), \(I\), \(H\), and F444W. Extinction
remains high in the \(H\) band used for Cepheid distances but
falls to \(0.664\,A_V\) at \(4.44\,\mu\mathrm{m}\).}
\end{figure}

Dust usually reddens a supernova as it dims it.
The large grains in our model (Appendix~\ref{app:echo})
produce nearly equal extinction at 0.44 and
\(0.55\,\mu\mathrm{m}\) (Fig.~\ref{fig:extinction_curve}).
Here \(A_\lambda\) denotes monochromatic extinction at
wavelength \(\lambda\) in micrometers. For \(A_V=0.20\)~mag
we find \(A_{0.44}-A_{0.55}\simeq-0.006\)~mag.

\begin{figure*}[t]
\centering
\includegraphics[width=\textwidth]{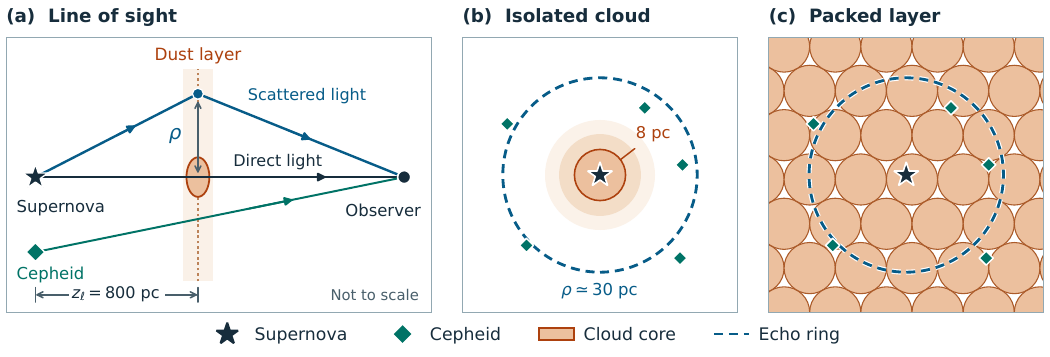}
\caption{\label{fig:spatial_geometry}Direct and scattered light.
(a) At a fixed delay, the echo probes a ring of radius \(\rho\)
in a layer of dust at distance \(z_\ell\) in front of the supernova.
(b) An isolated cloud of Gaussian width 8~pc leaves little dust
on the \mbox{30-pc} ring or along the Cepheid sightlines. (c) In a packed
layer, neighboring clouds dim the Cepheids and scatter light into
the echo. We truncate each packed cloud at one Gaussian width.
Both projections use the same schematic Cepheid positions.}
\end{figure*}

\begin{figure*}[t]
\centering
\includegraphics[width=\textwidth]{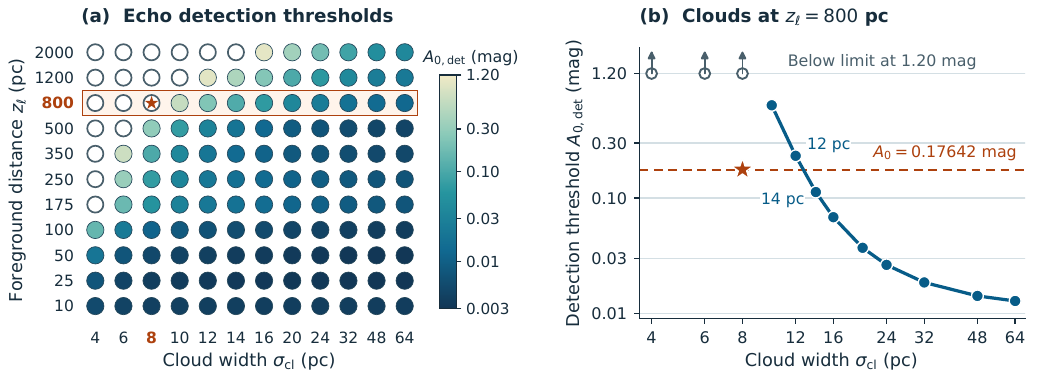}
\caption{\label{fig:echo_columns}Echo detection thresholds for
clouds centered on the supernova sightline. (a) Color gives
the lowest peak extinction \(A_{0,\rm det}\) at which any predicted
echo reaches its image limit. Rows correspond to the distances
tested and columns to the cloud widths. (b) The curve shows the
highlighted row at 800~pc on logarithmic axes. Open circles in (a)
and arrows in (b) indicate that no echo reaches its limit up to
1.20~mag. The dashed line marks the reference peak extinction
\(A_0=0.17642\)~mag from the gray screen calculation in
Appendix~\ref{app:echo}. Stars mark the \mbox{8-pc} cloud at 800~pc.}
\end{figure*}

A wider wavelength range can reveal nearly gray dust
\cite{riess2000}. In our model, extinction falls from \(H\)
to \(4.44\,\mu\mathrm{m}\)
(Fig.~\ref{fig:extinction_curve}).
Near maximum light, the isolated \mbox{0.20-mag} cores of
Sec.~\ref{sec:columns} would make the selected calibrators
about 0.03~mag redder than Hubble-flow supernovae in the
color measured through the 1.62 and \(4.44\,\mu\mathrm{m}\)
filters (\(\mathrm{F162M}-\mathrm{F444W}\)).

Even when a cloud leaves the optical color almost unchanged,
it can reveal itself through a light echo. Scattered photons
reach us later because they travel farther than photons on
the direct path [Fig.~\ref{fig:spatial_geometry}(a)].
If the echo is unresolved, light from earlier phases blends
with the direct light and can alter the observed color evolution \cite{bulla2018}. Resolved echoes around SN~2006X, SN~2007af, and SN~2014J
trace dust away from the direct sightline
\mbox{\cite{wang2008echo,echopaper,yang2017echo}}.
Let \(c\) be the speed of light. In a thin dust layer a
distance \(z_\ell\) in front of the supernova, light delayed
by \(t\) scatters from a ring of projected radius \(\rho\)
given by \cite{patat2005}
\begin{equation}
 \rho^2=(ct)^2+2z_\ell ct .
 \label{eq:echo_radius}
\end{equation}

In our first image of SN~1998aq, the echo of maximum light
has a delay of about 690 days. For a dust layer 800~pc in front
of the supernova, the echo ring has a radius of 30~pc.
A cloud well inside this ring can dim the supernova with little effect on
the echo [Fig.~\ref{fig:spatial_geometry}(b)].

For a Gaussian cloud of width \(\sigma_{\rm cl}\) and peak
visual extinction \(A_0\), the extinction at projected
distance \(r\) from the cloud center is
\begin{equation}
 A_V(r)=A_0\exp[-r^2/(2\sigma_{\rm cl}^2)].
 \label{eq:cloud_profile}
\end{equation}
For a centered cloud the direct extinction equals \(A_0\).
Our reference peak extinction, \(A_0=0.17642\)~mag
(about 0.18~mag), is the gray extinction needed to
produce \(b_{\rm ref}\) in the screen model of
Appendix~\ref{app:echo}.

\begin{figure*}[t]
\centering
\includegraphics[width=\textwidth]{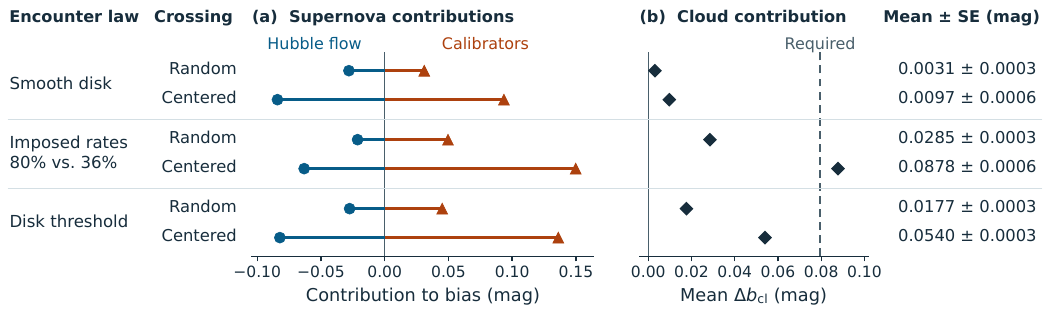}
\caption{\label{fig:responses}Contributions to the bias for \mbox{8-pc} clouds at 800~pc
with the reference peak extinction. Only centered crossings at the
imposed rates of 80\% for calibrators and 36\% for Hubble-flow
supernovae reach the target.
(a) Direct contributions from Hubble-flow supernovae
(circles) and calibrators (triangles). In these simulations
the isolated clouds do not dim Cepheids in the calibrator
hosts or in the galaxies that anchor the distance scale.
(b) The diamonds show the net cloud contribution after we
repeat the selection and refit the ladder. The rightmost column lists means and Monte Carlo
standard errors (SE) from 1024 paired catalogs. The dashed line
marks the 0.0795~mag that clouds must supply in our reference
model for ordinary dust.}
\end{figure*}

The finite duration of the supernova light curve broadens
the echo ring. We integrate the light curve in the
single-scattering approximation. For five calibrators we
predict how much the echo brightens or fades between two
Hubble Space Telescope (HST) images. We compare this signed
change with a limit estimated from nearby blank positions
and checked with artificial echoes (Appendix~\ref{app:echo}).

For SN~1998aq, doubling the cloud width from 8 to 16~pc
leaves the direct extinction unchanged but makes the echo
about 200 times stronger. At a dust distance of 800~pc,
the ring lies nearly four Gaussian widths from the cloud
center in the first case and only two in the second. For
the reference \(A_0\), the signal rises from 0.012 to 2.386
times the image limit.

At 800~pc and the reference peak extinction, increasing
the Gaussian width from 12 to 14~pc raises the predicted
echo signal above the image limit on at least one sightline
[Fig.~\ref{fig:echo_columns}(b)]. We adopt \mbox{8-pc} clouds at 800~pc
for the ladder simulations.
Even at \(A_0=1.20\)~mag, a centered \mbox{8-pc} cloud produces no
detectable echo. At the reference
extinction, an untruncated \mbox{8-pc} Gaussian cloud contains about
\(33\,M_\odot\) of dust.

For off-center clouds we compute both extinction and echo
brightness at the cloud's position. All isolated \mbox{8-pc} clouds
tested at 800~pc satisfy the limit from the outer echo ring
of SN~2007af.

An isolated cloud can therefore dim a supernova with
little trace in its optical color or in the echo images.
\subsection{How often clouds obscure supernovae}
\label{sec:rates}

If the two samples encounter clouds at similar rates, most
of the dimming cancels. How much more often must clouds
obscure calibrators, and can survey selection or host
geometry account for the difference?

In this test we center one \mbox{8-pc} cloud with the reference
peak extinction on a randomly chosen calibrator in each
selected host. Even the closest pair is 2.32~kpc apart
(Appendix~\ref{app:positions}), so one cloud obscures only one
calibrator. In the Hubble flow we center a cloud on each
selected supernova. We vary the two encounter
rates independently and simulate 512 catalogs for each
pair. With WH for calibrators, ordinary dust contributes
0.096~mag on average. Among the rate pairs that reach \(b_{\rm ref}\) on average,
the fraction of calibrators obscured before survey selection
exceeds the Hubble-flow fraction by at least 38 percentage
points. A smaller ordinary dust contribution would require a
still larger difference.

A brightness limit could remove more obscured supernovae
from the Hubble flow \cite{riello2005}. We apply the \mbox{18.5-mag}
limit of the Zwicky Transient Facility (ZTF) Bright Transient
Survey to the deeper Complete Astronomical Transient
Survey within 150~Mpc (CATS150)
\cite{perley2020,cats150astro2025,cats150data}. At the low-redshift end of the Hubble flow, 57 classified events
meet this cut. After 0.45~mag of dimming, 53 still qualify. Even if we count
four unclassified events as lost, the bias is at most 0.016~mag for equal weights
and a common initial obscured fraction (Appendix~\ref{app:archives}).

\begin{figure*}[t]
\centering
\includegraphics[width=\textwidth]{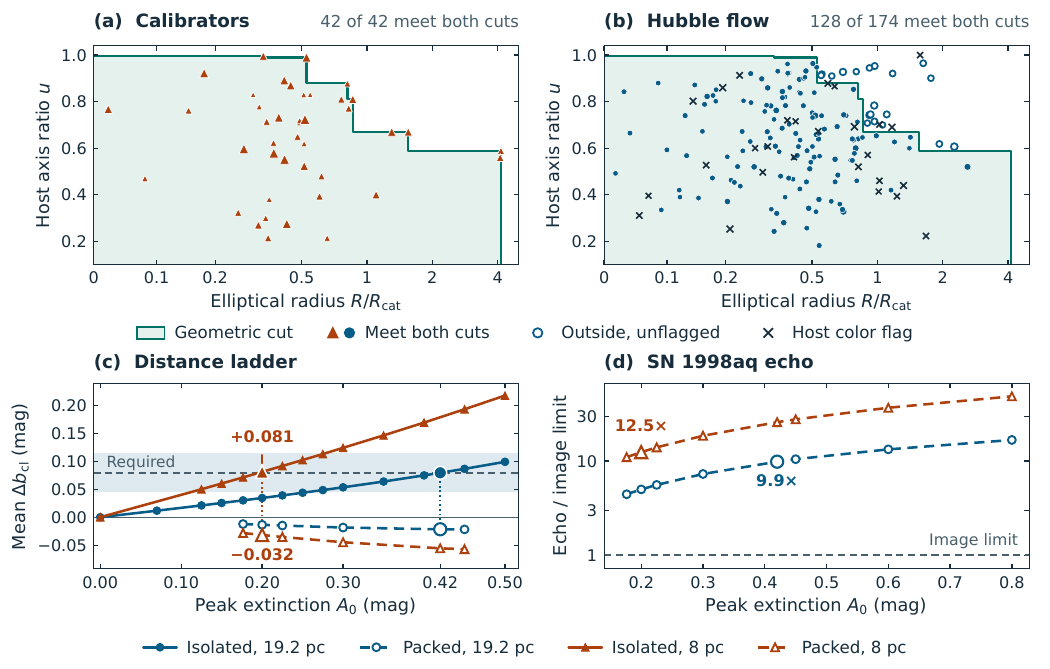}
\caption{\label{fig:columns}Host geometry, cloud contribution, and
light echoes. In panels (a) and (b), shading shows which sightlines meet
the geometric cut. We use the coordinates from the light
curves, as in the isolated cloud model. The axes show
elliptical radius \(R\) in units of the host semimajor axis
\(R_{\rm cat}\) and the ratio \(u\) of minor to major axis.
The radial scale is linear up to 0.15 and logarithmic beyond. Symbol
area increases with absolute ladder weight. The color cut excludes
flagged hosts even inside the boundary. (c) Mean cloud
contribution with the original scatter in calibrator magnitudes. For
Table~\ref{tab:cloud_summary} we adjust this scatter to match
the data before testing individual catalogs. The dashed line
and band give the required cloud contribution and its
\(1\sigma\) uncertainty. Dotted lines connect models at fixed
peak extinction. (d) Median echo signal from packed layers for
SN~1998aq in units of the image limit. In (c) and (d), 8 and
19.2~pc are the maximum impact parameters for isolated clouds and
the outer radii for packed clouds. Highlighted points use 1024 catalogs each.}
\end{figure*}

In a smooth disk, the chance of hitting a cloud increases
toward the galaxy center and with disk inclination
\cite{xilouris1999disk,holwerda2015disk,duarte2026}
(Appendix~\ref{app:disk}). For supernovae with measured
host geometry, the mean encounter probabilities are 51\%
for calibrators and 50\% for Hubble-flow supernovae. The
dimming therefore nearly cancels, even when every crossing
passes through the cloud center (Fig.~\ref{fig:responses}).

We next assign clouds to all supernovae whose encounter
probability exceeds a threshold. Even the threshold that maximizes
the bias at fixed weights falls short. In Fig.~\ref{fig:responses}(b)
only centered crossings at the imposed rates of 80\%
for calibrators and 36\% for Hubble-flow supernovae reach
the target. We obtained these rates by maximizing
the bias subject to limits on survey losses
(Appendix~\ref{app:disk}).

We now allow the limiting radius for obscuration to grow
with disk inclination. We use the same boundary for both
samples and choose the one that maximizes the supernova
contribution at fixed weights (Appendix~\ref{app:disk}).
SH0ES selected spiral hosts from optical images \cite{riess2022}.
To favor star-forming hosts, we exclude galaxies flagged on the
basis of their colors in the NASA/IPAC Extragalactic Database
Local Volume Sample (\mbox{NED-LVS})
\cite{cook2023ned,ned2026lvs}.

With the light-curve coordinates in Figs.~\ref{fig:columns}(a)
and~\ref{fig:columns}(b), these cuts select all 42 calibrators
and 128 of the 174 Hubble-flow supernovae with measured
host geometry. For supernovae with unknown host
geometry, we maximize the bias at fixed weights by assigning
clouds only to those whose dimming raises \(H_0\)
(Appendix~\ref{app:missing_geometry}). Even then, clouds obscure
55\% of the Hubble-flow sample before survey selection.

\begin{table}[!htb]
\caption{\label{tab:cloud_summary}Mean cloud contribution (mag) in all
catalogs and in those passing the calibrator and echo checks
\(D\). We scale the calibrator fluctuations by 0.85 to match
the observed scatter. The control uses independent catalogs.
We round the reference peak extinction \(A_0\) to 0.176~mag.
Sightlines are uniform in area within each listed radius.
We measure the offset \(r\) from the cloud center in units
of the Gaussian width \(\sigma_{\rm cl}=8\)~pc.}
\centering\small
\setlength{\tabcolsep}{1.5pt}
\renewcommand{\arraystretch}{1.06}
\begin{tabular*}{\linewidth}{@{\extracolsep{\fill}}lrrrr@{}}
\tabletop
\tablehead{Offset \(r\)} & \tablehead{\shortstack{\(A_0\)\\(mag)}} & \tablehead{\shortstack{All\\(mag)}} & \tablehead{Pass rate} & \tablehead{\shortstack{Passing\\(mag)}} \\
\midrule
No cloud & 0.000 & 0.0000 & 114/512 (22.3\%) & 0.0000 \\
\(r\leq 2.4\sigma_{\rm cl}\) & 0.176 & 0.0301 & 156/1024 (15.2\%) & 0.0308 \\
\(r\leq 2.4\sigma_{\rm cl}\) & 0.420 & 0.0793 & 21/1024 (2.1\%) & 0.0649 \\
\(r\leq 1.5\sigma_{\rm cl}\) & 0.250 & 0.0782 & 161/1024 (15.7\%) & 0.0791 \\
\(r\leq \sigma_{\rm cl}\) & 0.200 & 0.0810 & 217/1024 (21.2\%) & 0.0809 \\
\tablebottom
\end{tabular*}
\end{table}

Much of the dimming therefore cancels. A random crossing of
the reference cloud dims a supernova by 0.058~mag on average.
The bias after refitting is only 0.030~mag
(Table~\ref{tab:cloud_summary}). At fixed ladder weights, the
bias is 49\% of the mean dimming per crossing. To supply
0.080~mag, clouds must therefore dim supernovae by about
0.16~mag per crossing.

\subsection{Mean dimming and scatter among calibrators}
\label{sec:columns}

Even strong extinction adds little scatter if it dims
the calibrators by similar amounts. A supernova behind the
center of a cloud appears much fainter than one seen through
its edge. If every sightline passes through a cloud core,
the dimming is more uniform and can mimic a change in the
absolute magnitude of Type Ia supernovae.

We compare two distributions of sightlines through clouds
of Gaussian width 8~pc placed 800~pc in front of the same
supernovae. For offsets \(r\) distributed uniformly in area
out to 19.2~pc, a peak extinction of 0.42~mag produces a mean
dimming of 0.14~mag per crossing. Restricting sightlines to
the inner 8~pc raises the mean to 0.16~mag even at a peak
extinction of only 0.20~mag. Both distributions produce a
bias of about 0.08~mag [Fig.~\ref{fig:columns}(c)].

We test for excess scatter and for individual faint outliers.
For each simulated catalog, we refit the data using only the
supernovae retained in that simulation. We require both the
weighted root-mean-square (RMS) residual and the largest
positive residual of the simulated calibrators to be no
larger than their observed counterparts. All five imaged
calibrators must survive selection, with predicted echoes
below the image limits. We denote these joint checks by \(D\).

Even without clouds, the simulations overpredict the
calibrator scatter. This has little effect on the mean bias
in Fig.~\ref{fig:columns}(c) but makes the residual checks
harder to pass. For Table~\ref{tab:cloud_summary} we scale
the calibrator fluctuations by 0.85 to match the data,
leaving the dust signals unchanged
(Appendix~\ref{app:column_controls}).

Concentrating crossings in the core while reducing
\(A_0\) from 0.42 to 0.20~mag barely changes the mean bias
but raises the pass rate from 2.1\% to 21.2\%, close to
the cloud-free rate of 22.3\%. In catalogs that pass, the
mean cloud contribution is 0.065~mag for offsets up to 19.2~pc
and 0.081~mag for core crossings. Combining the core contribution with
the reference bias from ordinary dust yields
\(H_{0,\rm eq}=73.1\,\hu\).

In the 217 catalogs that pass \(D\) for core crossings,
we also combine the two dust contributions catalog by
catalog. The mean bias corresponds to \(H_{0,\rm eq}=73.0\,\hu\),
and the sum reaches \(b_{\rm ref}\) in 105 catalogs.
Alternatively, we assign each unflagged supernova with
unknown host geometry a 50\% chance of obscuration. Among
catalogs that pass \(D\), the mean cloud contribution then
falls to 0.063~mag (Appendix~\ref{app:missing_geometry}).

With the most favorable assignment for supernovae with
unknown host geometry, isolated cores can supply the required
bias in catalogs that pass the calibrator and echo checks. Can the same clouds
spare nearby Cepheids and match the Hubble-flow contrast?
\section{Clouds in the host disk}
\label{sec:spatial}

\subsection{Cepheid dimming and echoes in dense layers}

If clouds lie at random with respect to supernovae, they
must cover most of the disk to obscure most calibrators.
They then dim the Cepheids as well and scatter light into
the echo [Fig.~\ref{fig:spatial_geometry}(c)].

The boundary in Fig.~\ref{fig:columns}(a) gives the limiting
radius as a function of the host axis ratio. In hosts that
meet the color cut, we pack \mbox{8-pc} cores side by side within the
corresponding projected ellipse, covering 91\% of its interior
(Appendix~\ref{app:positions}). Over 1024 catalogs the layer
obscures 86\% of calibrators and 50\% of Hubble-flow
supernovae before selection. Yet the layer lowers the
inferred \(H_0\). Dimming the Cepheids in the calibrator
hosts cancels most of the calibration bias. The dimming of
Hubble-flow supernovae then outweighs the remaining bias.

The clouds dim Cepheids in the near infrared with almost
no change in their optical \(V-I\) color. A color correction
therefore cannot remove the dimming. For ordinary dust, near-infrared distances are
less sensitive to the extinction law than optical distances
\cite{mortsell2022,cepheid2026,broutriess2024}.
SH0ES uses the optical color of a Cepheid to correct its
near-infrared magnitude \cite{riess2022}. Let \(m_V\),
\(m_I\), and \(m_H\) be the apparent magnitudes in the
\(V\), \(I\), and \(H\) bands, and \(A_V\), \(A_I\), and
\(A_H\) the corresponding extinctions. The corrected
Wesenheit magnitude \(m_H^W\) and its change due to
extinction \(\Delta m_H^W\) are
\begin{align}
 m_H^W       &= m_H-R_W(m_V-m_I),\\
 \Delta m_H^W &= A_H-R_W(A_V-A_I),
 \label{eq:wesenheit_cloud}
\end{align}
where \(R_W=0.386\) is the color coefficient. For the adopted grains, \(A_H\) is substantial
and \(A_V-A_I\) is small and slightly negative
(Fig.~\ref{fig:extinction_curve}). The color correction therefore
slightly increases the residual dimming.

The sign of the Cepheid contribution depends on which
galaxies the clouds obscure. Dimming Cepheids in a calibrator
host makes the galaxy appear farther away and its supernova
intrinsically more luminous. Water masers fix the geometric distance to the
anchor galaxy NGC~4258 \cite{reid2019maser}. Dimming its Cepheids therefore
lowers the luminosity we assign to all Cepheids and shortens
the inferred distances to the calibrator hosts.

For packed cores with \(A_0=0.20\)~mag, extinction toward the
calibrators adds 0.140~mag to the bias, but Cepheid dimming
in the same hosts cancels 0.126~mag of that contribution.
Extinction toward the Cepheids in NGC~4258 adds back
0.032~mag. The Hubble-flow contribution of \(-0.077\)~mag
more than offsets the remaining shift.

After selection and refitting, the cloud contribution is
\(+0.081\)~mag for isolated cores and \(-0.032\)~mag for
the packed layer [Fig.~\ref{fig:columns}(c)]. Adding the
packed layer to the reference ordinary dust model lowers
\(H_{0,\rm eq}\) from \(70.4\) to \(69.4\,\hu\).

The cloud contribution is also negative for randomly placed cores
(\(-0.027\)~mag) and for packed \mbox{19.2-pc} clouds with a peak
extinction of 0.42~mag (\(-0.022\)~mag).

For packed cores to supply 0.080~mag, the bias in the
Cepheid distances to the calibrator hosts must fall to 12\%
of its predicted value or less. This estimate holds the
sample and the supernova and anchor contributions fixed.
If we reduce Cepheid dimming by the same fraction in the
hosts and NGC~4258, the positive anchor contribution also
shrinks. Even with no Cepheid dimming, extinction in the
Hubble flow cancels more than half the calibrator contribution,
leaving a net cloud bias of only 0.063~mag after selection.

The high covering fraction also makes the layer visible
in scattered light. The echo ring of SN~1998aq misses an
isolated \mbox{8-pc} core but crosses neighboring cores in
a dense layer.
To estimate the mean extinction around the ring, we multiply
the mean extinction per crossing by the covering fraction.
For a cloud truncated at radius \(R_{\rm cl}\), the mean
extinction per crossing \(\langle A_V\rangle_{\rm hit}\)
is the area average of Eq.~\eqref{eq:cloud_profile} over
the cloud disk,
\begin{equation}
 \langle A_V\rangle_{\rm hit}=
 \frac{2A_0\sigma_{\rm cl}^2}{R_{\rm cl}^2}
 \left[1-e^{-R_{\rm cl}^2/(2\sigma_{\rm cl}^2)}\right].
 \label{eq:hit_column}
\end{equation}
For an \mbox{8-pc} core the mean extinction per crossing is \(0.787A_0\).
At \(A_0=0.20\)~mag, the area average for the packed layer is
0.143~mag. A uniform layer at 800~pc would reach the image limit
for SN~1998aq at just 0.011~mag of extinction. We therefore expect
an echo about 13 times as bright as the limit.

We calculate the echo for each cloud arrangement, allowing
for extinction along both the direct and scattered paths and
for noise in the images. For SN~1998aq the median signal
exceeds the image limit by a factor of 12.5 for packed \mbox{8-pc}
cores with \(A_0=0.20\)~mag and by a factor of 9.9 for packed
\mbox{19.2-pc} clouds with \(A_0=0.42\)~mag [Fig.~\ref{fig:columns}(d)].
Both arrangements exceed the limit in all 1024 realizations,
as do randomly placed cores.

For four of the five supernovae, the detection thresholds
for a uniform layer at 800~pc range from 0.0112 to
0.0175~mag, about a tenth of the 0.16~mag needed per crossing
(Sec.~\ref{sec:rates}). Even the weakest limit is only
0.080~mag (Appendix~\ref{app:echo}). To explain the
remaining bias, a cloud must therefore produce a much larger dust column on the
direct sightline than the mean column around the echo ring.

\begin{figure*}[t]
\centering
\includegraphics[width=\textwidth]{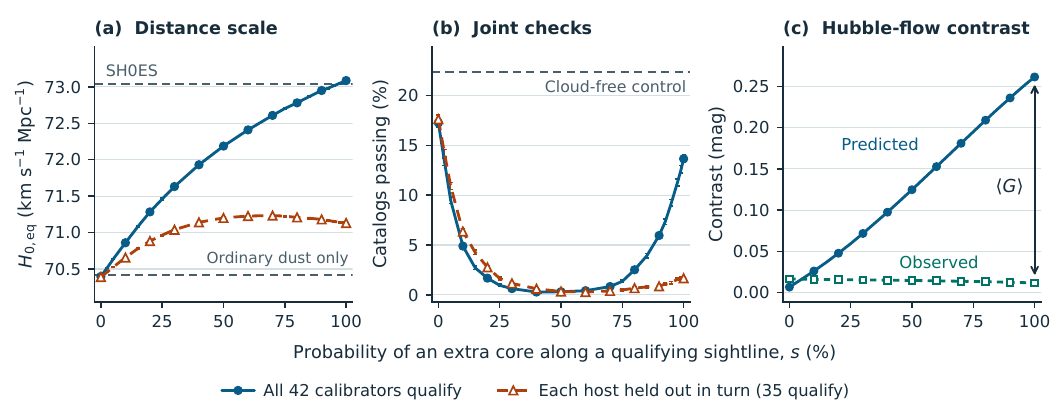}
\caption{\label{fig:alignment}Effect of placing an extra cloud core
in front of each qualifying supernova with probability \(s\).
We use the same 8192 catalogs at each \(s\). The surrounding
layer covers a fraction \(f=0.01\) of the area even at \(s=0\), and each core
has \(A_0=0.35\)~mag. In panels (a) and (b), one boundary includes all 42
calibrators. When we derive the boundary for each host from
the other hosts, 35 calibrators still qualify. Error bars show one Monte Carlo
standard error. In (b) the dashed line
shows how often catalogs without clouds (\(f=s=0\)) pass the
calibrator and echo checks \(D\). (c) When all 42 qualify, the predicted
contrast grows while the observed contrast for the same
surviving events changes little. The arrow marks \(\langle G\rangle\)
at \(s=1\), where \(G\) is the predicted contrast minus the
observed contrast and angle brackets denote the catalog
mean.}
\end{figure*}

\subsection{Clouds concentrated on supernova sightlines}
\label{sec:alignment}

To obscure supernovae while sparing the Cepheids and echo
rings, we concentrate clouds along supernova sightlines.
We keep a random subset of the packed cores that covers
a fraction \(f\) of the area on average. In either sample,
each supernova that meets the host cuts receives an extra
core with probability \(s\). We draw its center uniformly
over a disk of radius 8~pc around the sightline.

A random sightline through the layer crosses \(f\) cores
on average. A sightline to a supernova that meets the cuts
crosses \(f+s\). The mean extinction per crossing is the
same in both cases, and extinctions add where cores overlap.
For \(f>0\), the ratio \(\mathcal R\) of mean visual extinction
toward qualifying supernovae to that along random sightlines
in their surroundings is
\begin{equation}
 \mathcal R =
 \frac{\langle A_V\rangle_{\rm SN}}
      {\langle A_V\rangle_{\rm surroundings}}
 = 1+\frac{s}{f} .
 \label{eq:beam_ratio}
\end{equation}
With \(f=0.01\) and \(s=1\), the mean extinction toward
qualifying supernovae is 101 times that in their surroundings.

An extra core 800~pc in front of a supernova extends at most 16~pc
from the direct sightline. The echo rings have radii of 29--106~pc.
The closest cataloged Cepheid to any of the supernovae is
181~pc away in projection. Only the surrounding clouds can
dim these Cepheids or contribute to the measured echoes.

The farther a cloud lies from a supernova, the harder it
is to detect in an echo. At a delay of 690 days, moving the
cloud from 80 to 800~pc increases the ring radius from 10 to
30~pc. But the association with dense regions also weakens.
In a three-dimensional map of dust near the Sun
\cite{edenhofer2024}, we follow sightlines from the densest
1\% of cells. The dust density is 2.88 times the mean at
80~pc and shows no excess at 800~pc.

\subsection{Selecting supernovae by host environment}
\label{sec:host_geometry}

We compare two boundaries in radius and inclination, keeping
the host color cut fixed. One maximizes the estimated bias,
including the effect on Cepheids in the hosts and NGC~4258.
The other is the smallest boundary that includes all
42 calibrators.

For the boundary that includes all 42 calibrators, we use
the more precise coordinates in the Pantheon+ redshift
table. The number of qualifying Hubble-flow supernovae
increases from 128 in Fig.~\ref{fig:columns}(b) to 129
(Appendix~\ref{app:disk}). Across both rungs, 189 supernovae
have measured geometry and meet the host color cut.
Of these, 171 lie inside the boundary. We assign each of
the 63 Hubble-flow supernovae that meet the color cut but
lack measured geometry a probability of \(171/189\) of lying
inside. This accounts for most of the increase in the
expected fraction of qualifying Hubble-flow supernovae
from 55\% in Sec.~\ref{sec:rates} to 78\%.

With more Hubble-flow supernovae obscured, each core must
block more light to produce the same bias. At \(f=0.01\)
and \(s=1\), we find \(H_{0,\rm eq}=72.0\,\hu\) for a peak
extinction of 0.20~mag. At 0.35~mag we obtain \(73.1\,\hu\)
(Table~\ref{tab:alignment}, third row).

The other boundary includes only 25 calibrators. With
the same clouds, \(H_{0,\rm eq}\) rises to \(73.5\,\hu\).
Only 85 of 8192 catalogs pass \(D\), however, compared with
1119 when all 42 calibrators qualify.

With all 42 calibrators qualifying, \(H_{0,\rm eq}\)
increases steadily with \(s\), but the pass rate first falls
and then recovers [Figs.~\ref{fig:alignment}(a) and~\ref{fig:alignment}(b)]. At
\(s=0.5\), roughly half the calibrators receive an extra core
and the rest do not. Only 25 of 8192 catalogs pass. As \(s\)
approaches unity, the dimming again resembles a common shift
in the calibrated absolute magnitude.

\begin{table}[tb]
\caption{\label{tab:alignment}Dependence of \(H_{0,\rm eq}\) on the
geometric boundary. Each qualifying supernova receives an extra core
(\(s=1\), \(A_0=0.35\)~mag). For each covering fraction \(f\), we count
how many of the 42 calibrators qualify before survey selection
(Cal.) and report the expected fraction of the 238 Hubble-flow
supernovae that qualify (Flow). We compute \(H_{0,\rm eq}\)
from all 8192 catalogs using the reference ordinary dust contribution.
The last column counts catalogs passing the calibrator and echo
checks. In the cloud-free control, 1832 catalogs pass.}
\centering\small
\setlength{\tabcolsep}{1.5pt}
\renewcommand{\arraystretch}{1.06}
\begin{tabular*}{\linewidth}{@{\extracolsep{\fill}}lrrrcr@{}}
\tabletop
\tablehead{Boundary} & \tablehead{\(f\)} & \tablehead{Cal.} & \tablehead{Flow} & \tablehead{\shortstack{\(H_{0,\rm eq}\)\\(\hu)}} & \tablehead{Passes} \\
\midrule
Largest response & 1\% & 25 & 39\% & 73.5 & 85 \\
All calibrators & 5\% & 42 & 78\% & 73.0 & 110 \\
All calibrators & 1\% & 42 & 78\% & 73.1 & 1119 \\
Host held out & 1\% & 35 & 78\% & 71.1 & 136 \\
\tablebottom
\end{tabular*}
\end{table}

We also set the boundary for each host using only the
other hosts. This excludes seven of the 42 calibrators
without changing which Hubble-flow supernovae qualify.
The result falls to \(H_{0,\rm eq}=71.1\,\hu\).

\begin{figure*}[t]
\includegraphics[width=\textwidth]{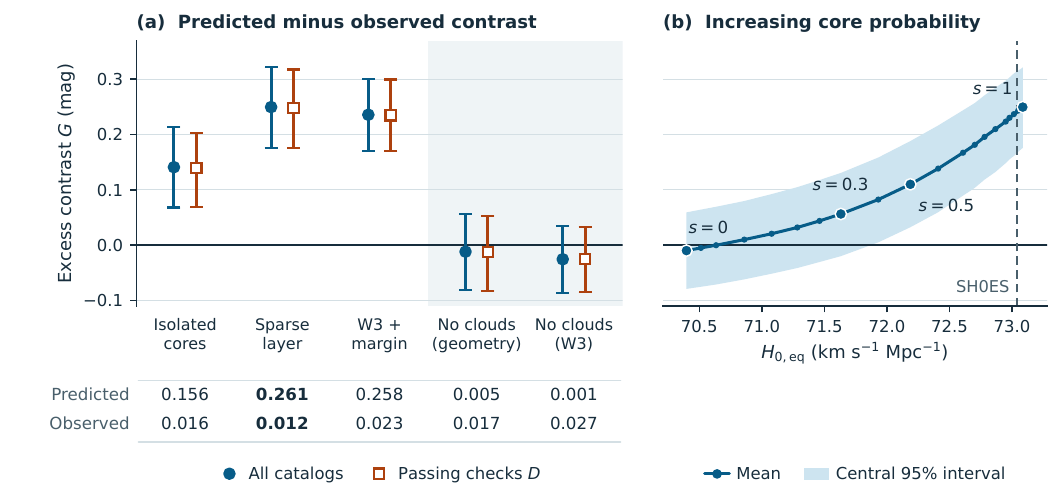}
\caption{\label{fig:flow}Predicted and observed brightness contrasts
within the Hubble flow. We compare the mean standardized
magnitudes of Hubble-flow supernovae that meet each model's
host cuts with those that do not. A positive contrast means
that the first group is fainter. We subtract the observed
contrast from the predicted contrast for the same events
to obtain \(G\).
(a) Points and bars show means and central 95\% intervals for all
catalogs (circles) and for those passing the calibrator and echo
checks \(D\) (squares). The two rows below the plot give the mean
predicted and observed contrasts in mag over all catalogs. The first
three models yield \(H_{0,\rm eq}\simeq73.1\,\hu\). For the
two controls we apply the geometric and \(12\,\mu\mathrm{m}\)
(W3) brightness cuts to the same catalogs without clouds. In both W3 comparisons we allow for local
sky fluctuations when setting the threshold.
(b) For the sparse layer in Fig.~\ref{fig:alignment}(c),
increasing the probability \(s\) of an extra core raises both
\(H_{0,\rm eq}\) and \(G\). Points give
means over 8192 catalogs with the reference \(\Delta b_{\rm ord}\).
The band spans the central 95\% of \(G\). The dashed line marks
the historical SH0ES value.}
\end{figure*}

Could local infrared brightness select the seven excluded
supernovae without also selecting Cepheids in the same
galaxies? We examine the \(12\,\mu{\rm m}\) band (W3) of
the Wide-field Infrared Survey Explorer (WISE)
\cite{wright2010wise,lang2014unwise,cluver2025},
using images from unWISE and AllWISE \cite{unwisedata,allwiseatlas}.
In each host we set the W3 threshold at the faintest of
the excluded supernova sites. This is the highest threshold
that retains all seven supernovae. Even so, 638 of 666 Cepheids meet
the threshold on unWISE maps at \mbox{2-kpc} resolution. If a
dust layer covers these regions, it also dims the Cepheids
behind it. At the mean extinction per core crossing, this
would cancel 93\% of the bias from obscuring the seven
supernovae.

We therefore return to the geometric boundary that includes
all 42 calibrators. In a layer with \(f=0.01\), \(s=1\),
and \(A_0=0.35\)~mag, every calibrator lies behind an extra
core. Of the 8192 catalogs, 501 pass the calibrator and
echo checks \(D\) and reach \(b_{\rm ref}\) through the
combined bias from ordinary dust and clouds. The same rule
also dims Hubble-flow supernovae in similar environments. We can
test that prediction directly in the Hubble flow.
\section{Constraints from supernova brightness and color}
\label{sec:flow}

\subsection{Brightness contrasts in the Hubble flow}
\label{sec:contrast}

If dust dims all calibrators equally, it shifts the
luminosity we infer for Type Ia supernovae without adding
scatter. The Hubble flow offers a separate test. At fixed
redshift, are supernovae that meet the host cuts of
Sec.~\ref{sec:bias} fainter than those that do not?
This comparison is independent of Cepheid distances and \(H_0\).

For the 174 Hubble-flow supernovae with measured host
geometry we fit a common intercept and a magnitude offset
between the two groups using the published covariance
\cite{riess2022}. At fixed redshift, the 129 supernovae
that meet the host cuts are \(0.025\pm\nobreak 0.020\)~mag fainter
on average than the other 45. We retain the 64 events without measured geometry in
the distance fit but omit them from this comparison.

Dust can push faint supernovae below a survey limit.
For each simulated catalog we therefore compare predicted
and observed contrasts using the same surviving events.

As \(s\) increases, the predicted contrast grows while the
observed contrast changes little [Fig.~\ref{fig:alignment}(c)].
At \(s=1\) every supernova that meets the host cuts lies
behind an extra core. The sparse layer then predicts a
mean contrast of 0.261~mag across 8192 catalogs. For the
same selected events the observed contrast averages
0.012~mag, compared with 0.025~mag for the full sample
of 174 [Fig.~\ref{fig:flow}(a)]. The model overpredicts the
contrast in every catalog, including the 501 that pass
\(D\) and reach the target in combined dust bias
(\(\Delta b_{\rm ord}+\Delta b_{\rm cl}\geq b_{\rm ref}\)).

To test the effect of the color correction, we apply P23
to both data and simulations (Appendix~\ref{app:replay}).
For the same events the observed mean changes from 0.0118
to 0.0115~mag. The mean excess remains between 0.23 and
0.28~mag when we restrict the comparison to catalogs that pass
\(D\), adjust for survey, redshift, host, and light-curve
properties, or compare supernovae within survey and redshift
bins.

An independent sample of 305 Type Ia supernovae from
ZTF Data Release 2 \cite{dr2ztf,ztfsniadata} has no events in
common with Pantheon+. We apply the P23 color correction,
weight each supernova equally, and account for shared hosts
in the uncertainty. The 167 that meet the same geometry
and host color cuts are
\(0.028\pm\nobreak 0.019\)~mag fainter on average than the other
138. In ZTF, the color--luminosity relation depends on host
mass \cite{ginolin2025,popovic2025ztfdust}. Refitting the color,
stretch, host mass, and redshift terms to the ZTF data
increases the contrast to \(0.054\pm\nobreak 0.019\)~mag. Of the
138 supernovae outside the selected group, 113 meet the
geometric cuts but miss the host color cut. Grouping by
radius and inclination alone yields \(-0.010\pm\nobreak 0.026\)~mag
in Pantheon+ and
\(+0.003\pm\nobreak 0.033\)~mag in ZTF.

Two other models also overpredict the Pantheon+ contrast.
For isolated cores (Sec.~\ref{sec:columns}), the predicted and
observed contrasts for the same selected events average
0.156 and 0.016~mag, respectively. We also select
sites by W3 surface brightness on a common \mbox{20-kpc} scale.
For each host we set the threshold at the brightness of
the faintest calibrator site in the other hosts and allow
a margin for local sky fluctuations. This model gives
\(H_{0,\rm eq}=73.1\,\hu\). The mean contrast is
0.258~mag in the simulations and 0.023~mag for the
same selected events in the data.

\subsection{Limits on the cloud contribution}
\label{sec:cloud_contribution}

Obscuring fewer supernovae weakens the contrast. Can stronger
extinction on those sightlines restore the required bias
without excessive scatter among calibrators?

For each catalog that retains supernovae from both groups,
we compute \(G\), the predicted contrast minus the observed
contrast for the same events. We require the central 95\%
interval of \(G\) across these catalogs to include zero.
We also require the fraction of all catalogs passing \(D\)
to be at least half that in a cloud-free control with the
same ordinary dust law.

For the 1\% layer with a peak extinction of 0.35~mag,
the largest tested value of \(s\) consistent with the
observed contrast is 0.30 [Fig.~\ref{fig:flow}(b)]. At \(s=0.30\),
\mbox{\(H_{0,\rm eq}=71.6\,\hu\)}, but only 51 of 8192
catalogs pass \(D\), compared with 1832 without clouds.
Requiring both criteria limits the mean contribution from
this layer to 0.003~mag, corresponding to
\(H_{0,\rm eq}=70.5\,\hu\).

We next vary the peak extinction (0.20--0.60~mag), the
covering fraction, the probability \(s\) of an extra core, and
the geometric boundary. We repeat survey selection on the
same 1024 catalogs for each of the 3672 combinations
(Appendix~\ref{app:grid}).

For a fixed ordinary dust bias of 0.09502~mag,
1746 models reach \(b_{\rm ref}\) on average, but none meets
both criteria. The 19 that meet the pass-rate criterion
place an extra core in front of nearly every qualifying
supernova (\(s\geq0.975\)). All 19 overpredict
the contrast. Across these models, the lower end of the
central 95\% interval for \(G\) ranges from 0.167 to 0.275~mag.
A different set of 19 matches the observed contrast by
combining rarer crossings (\(s=0.25\)) with higher peak
extinctions (0.55 or 0.60~mag). These models produce too
much scatter among calibrators.

At fixed mean extinction, the minimum scatter increases
as crossings become rarer, even if every crossing produces
the same extinction. Let \(X\) be the extra
\(V\)-band extinction of a qualifying supernova before
selection and standardization. With probability \(s\),
\(X\) is the extinction \(A\) through a randomly placed
core. Otherwise \(X=0\). Denoting means by angle brackets
and variances by \(\operatorname{Var}\), we have
\(\langle X\rangle=s\langle A\rangle\) and, for \(s>0\),
\begin{equation}
 \frac{\operatorname{Var}(X)}{\langle X\rangle^2}
 =\frac{\operatorname{Var}(A)}{s\langle A\rangle^2}
 +\frac{1-s}{s}\geq\frac{1-s}{s}.
 \label{eq:core_scatter}
\end{equation}
At \(s=0.25\), the standard deviation of \(X\) is at least
\(\sqrt{3}\) times its mean. We test whether the calibrators
still show excess scatter after selection and standardization.
For each of the 19 models that reach the target and match the
contrast, at most one of 1024 catalogs passes both calibrator
residual checks. All 19 models fail the pass-rate criterion
even without the echo limits.

\begin{table*}[t]
\caption{\label{tab:stronger}The indicated supernovae follow WH with
\(R_B\) centered on 5.0. All others follow P23. (a) At
\(f=1/28\) the first two rows use the same geometry and color
cuts to measure the Hubble-flow contrast. Before survey selection, 129
supernovae meet these cuts and 45 do not. The third row compares host mass bins. In all three rows
the cuts for extra cores select 63 of the 174 events. Each row gives mean contrasts over 8192 catalogs.
Within each catalog we use the same events for the predicted and observed contrasts.
(b) Only calibrators follow WH. The relative pass rate compares
each cloud model with its cloud-free control, both with \(R_B\)
centered on 5.0. The control rates for \(D\) are \(838/8192\) and
\(1529/16\,384\) in the two sets. All three models match the observed
contrast. The last column indicates whether the ratio
reaches 0.5 in each set. \(H_{0,\rm eq}\) includes both
dust contributions, pooled across sets in (b).}
\centering\small
\setlength{\tabcolsep}{1.5pt}
\renewcommand{\arraystretch}{1.06}
\begin{minipage}[t]{0.48\textwidth}
\centering
(a) Stronger law at fixed cloud coverage\par\smallskip
\begin{tabular*}{\linewidth}{@{\extracolsep{\fill}}lcccc@{}}
\tabletop
 & \multicolumn{2}{c}{\tablehead{Ladder}} & \multicolumn{2}{c}{\tablehead{Contrast (mag)}} \\
\cmidrule(lr){2-3}\cmidrule(lr){4-5}
\tablehead{WH population} & \tablehead{\shortstack{\(\Delta b_{\rm ord}\)\\(mag)}} & \tablehead{\shortstack{\(H_{0,\rm eq}\)\\(\hu)}} & \tablehead{Model} & \tablehead{Data} \\
\midrule
Calibrators & 0.160 & 73.03 & 0.023 & 0.016 \\
Geometry and color & 0.055 & 69.59 & 0.160 & 0.014 \\
Host mass & 0.037 & 68.98 & 0.166 & 0.004 \\
\tablebottom
\end{tabular*}
\end{minipage}\hfill
\begin{minipage}[t]{0.48\textwidth}
\centering
(b) Repeated tests at three covering fractions\par\smallskip
\begin{tabular*}{\linewidth}{@{\extracolsep{\fill}}lrrrcc@{}}
\tabletop
 & \multicolumn{3}{c}{\tablehead{Relative pass rate}} & & \\
\cmidrule(lr){2-4}
\tablehead{\(f\)} & \tablehead{Original} & \tablehead{Repeat} & \tablehead{Pooled} & \tablehead{\shortstack{\(H_{0,\rm eq}\)\\(\hu)}} & \tablehead{\shortstack{Both sets\\\(\geq0.5\)?}} \\
\midrule
\(1/28\) & 0.520 & 0.472 & 0.489 & 73.03 & No \\
\(1/44\) & 0.550 & 0.520 & 0.531 & 73.02 & Yes \\
\(1/60\) & 0.567 & 0.534 & 0.546 & 73.01 & Yes \\
\tablebottom
\end{tabular*}
\end{minipage}
\end{table*}

Across all 3672 models, the contrast test alone allows
a mean cloud contribution of up to 0.101~mag. When we
also require at least half the cloud-free pass rate, 78
models meet both criteria. The largest mean cloud contribution on this grid is
0.015~mag, about a fifth of the required 0.080~mag.

In this model, cores with a peak extinction of 0.20~mag
cover \(1/28\) of the area. The boundary chosen to maximize
the estimated bias includes 25 of 42 calibrators and 63 of
174 Hubble-flow supernovae with measured geometry. Each qualifying supernova has
a 25\% chance of lying behind an extra core. In these same 1024 catalogs, ordinary dust contributes
0.092~mag on average. Adding the cloud contribution gives
a mean bias of 0.107~mag, or \(H_{0,\rm eq}=70.8\,\hu\).

For this model, 115 of 1024 catalogs pass \(D\), compared
with 223 without clouds. The maximum depends on the
threshold. At 40\%, 60\%, and 80\% of the control rate, the
largest
mean contributions from clouds are 0.026, 0.014, and 0.002~mag,
respectively. Even at 40\%, clouds supply only about a third
of the remaining 0.080~mag.
\subsection{A stronger extinction law for calibrators}
\label{sec:stronger}

Could ordinary dust make up the shortfall if it dimmed
calibrators more at a given reddening? Increasing \(R_B\)
for calibrators alone raises
the second term in Eq.~\eqref{eq:environment_bias} while
leaving the brightness contrast within the Hubble flow
unchanged.

We return to the 8192 paired catalogs of Sec.~\ref{sec:ladder}.
For calibrators we raise the center of the \(R_B\) distribution
from 4.3 to 5.0, keeping the reddening distribution and P23
correction fixed.
Ordinary dust alone then contributes 0.160~mag, giving
\(H_{0,\rm eq}=72.57\,\hu\). Without clouds, 838 catalogs
pass \(D\) when the \(R_B\) distribution is centered on
5.0, compared with 1832 when it is centered on 4.3. We change the law only along
supernova sightlines. A change throughout each galaxy would
require us to reassess the extinction toward Cepheids in the
hosts and anchors.

The cloud model with \(f=1/28\) in
Sec.~\ref{sec:cloud_contribution} adds 0.014~mag, bringing
\(H_{0,\rm eq}\) to \(73.03\,\hu\). Among the 174 Hubble-flow
supernovae with measured host geometry, we first compare the
63 that qualify for an extra core with the other 111. The mean contrast
is 0.043~mag in the simulations and 0.015~mag for the
same selected events in the data. The central 95\% interval for
\(G\) is \([-0.040,0.095]\)~mag.

If the stronger law reflects host properties, it should also
apply to Hubble-flow supernovae in similar hosts. We keep
the clouds fixed and use the broader cuts of Sec.~\ref{sec:bias}
to identify those hosts. All 42 calibrators and an estimated
186 of 238 Hubble-flow supernovae meet these cuts.

With these broader cuts, the predicted contrast is
0.023~mag when only calibrators follow the stronger law.
Applying the same law to Hubble-flow supernovae that meet
the cuts raises the contrast to 0.160~mag [Table~\ref{tab:stronger}(a)].
It also cancels two thirds of the ordinary dust bias, lowering
\(H_{0,\rm eq}\) to \(69.59\,\hu\). Even without clouds, we
predict a contrast of 0.143~mag and measure only 0.015~mag.
Applying the stronger law to all supernovae in hosts
above \(10^{10}M_\odot\) further reduces the bias and
predicts a similarly large contrast between mass bins.

We again restrict the stronger law to calibrators and
retest 13 models that matched the contrast and gave large
mean cloud contributions. For this initial selection only,
we lowered the relative pass-rate threshold from 50\% to 40\% (Appendix~\ref{app:grid}).

We require each model to meet both criteria of
Sec.~\ref{sec:cloud_contribution} in two independent sets of simulations. In each
set the cloud model and its cloud-free control use the
same \(R_B\) distribution centered on 5.0 for calibrators
[Table~\ref{tab:stronger}(b)]. For \(f=1/28\), the relative pass rates
of 0.520 and 0.472 fall on opposite sides of the 0.5
threshold.

Only two models meet both criteria in both sets. Each has a peak
extinction of 0.20~mag and \(s=0.25\). The mean dust
bias over all 24\,576 catalogs gives
\(H_{0,\rm eq}=73.02\,\hu\) at \(1/44\) coverage and
\(73.01\,\hu\) at \(1/60\). Ordinary dust accounts for
about 92\% of the bias in both models.

The ratios in Table~\ref{tab:stronger}(b) measure the effect
of adding clouds while keeping the calibrator \(R_B\)
distribution fixed. Across the two sets of cloud-free
simulations, shifting the center from 4.3 to 5.0 reduces
the number of catalogs passing \(D\) from 5278 to 2367
out of 24\,576. The pass rate falls to 45\% of its
original value.
With clouds, the pass rates at \(f=1/44\) and \(1/60\)
are 5.1\% and 5.3\%, respectively. Both are about 24\%
of the original rate.

Calibrator colors test the stronger law. The reference
WH model reproduces the P23 color--magnitude slope \cite{wojtak2024}.
Increasing \(R_B\) adds extinction in proportion to \(E(B-V)\),
so redder calibrators should remain fainter after the P23
correction.

We use host distances based on stellar measurements alone
and divide the calibrators by the color parameter \(c\) of
the Spectral Adaptive Light Curve Template model, version 2
(SALT2). After standardization, the 19 redder calibrators
(\(c\geq0\)) are on average 0.006~mag fainter than the 23
bluer ones (\(c<0\)). For \(R_B\) centered on 5.0 and \(f=1/28\),
the model predicts a mean difference of 0.037~mag. We
measure 0.004~mag after applying the same cuts to the data.
The scatter across simulations (0.064~mag) is larger than
the gap between prediction and measurement.

Infrared colors give a more sensitive test. We use the
10 calibrators and 17 Hubble-flow supernovae in CSP
\cite{uddin2024,burns2014colors}. Suppose calibrators
and Hubble-flow supernovae share the same intrinsic color
relation. Under WH with \(R_B\) centered on 4.3, the
probability that the data would favor P23 at least as
strongly as observed is 1.8\%. With \(R_B\) centered on 5.0, none of the 512 simulations
shows a preference for P23 as strong as that in the data.

Allowing for differences in intrinsic color weakens the
preference for P23. With \(R_B\) centered on 4.3, the
probability rises from 1.8\% to 6.4\% if we allow color
offsets with a prior width of 0.04~mag.
At 0.30~mag, CSP barely distinguishes the models
(Table~\ref{tab:colours} in Appendix~\ref{app:colours}).

With the \(R_B\) distribution centered on 5.0 and a
\mbox{0.04-mag} prior on each color offset, only 2 of 512 simulations favor P23
at least as strongly as the data do. With the
\mbox{0.30-mag} prior, 56 of 256 do so.
The best fit with this broader prior requires calibrators
to be intrinsically bluer than Hubble-flow supernovae at
fixed observed \(B-V\), by 0.14~mag in \(B-J\) and 0.17~mag
in \(B-H\). If the two samples differ
in intrinsic \(B\)-band luminosity, that difference could
explain the color offsets but would also affect the
supernova calibration.

In the second infrared data release of the Harvard-Smithsonian
Center for Astrophysics (CfAIR2) \cite{friedman2015}, the
preference for P23 depends on SN~2009Y. The published
photometric center lies \(12.8^{\prime\prime}\) from the
transient position measured with Swift. Excluding this
calibrator leaves a weak preference for WH
(Appendix~\ref{app:colours}).
\section{Discussion and conclusions}
\label{sec:discussion}

None of the host-dependent extinction models we tested
can explain the full historical SH0ES--Planck discrepancy.
Three quarters of the Hubble-flow supernovae with
measured host geometry meet the same cuts as the calibrators. Dimming shared by both groups largely cancels in the
distance fit.
In our reference simulations, ordinary dust dims
calibrators more per unit reddening even in similar hosts. The Hubble-flow
color correction therefore leaves the calibrators too faint. This mismatch accounts for
0.095~mag of the required 0.175~mag, leaving 0.080~mag
for clouds to explain.

An isolated cloud of large grains can dim a supernova with
little reddening and no detectable echo. A layer dense
enough to obscure most calibrators by chance would
produce detectable echoes and dim the Cepheids.
We would then overestimate the distances to the hosts
and hence the luminosities of their supernovae, largely
canceling the calibration bias. Clouds concentrated along supernova
sightlines can avoid both the Cepheids and the echo rings.
Frequent crossings would make Hubble-flow supernovae
in hosts like those of the calibrators much fainter than
the rest. Both Pantheon+ and ZTF show only a small
brightness contrast. Rarer, stronger crossings concentrate
the dimming in a few calibrators and produce too much
scatter. Of the 3672 cloud models, 78 match the observed
brightness contrast and retain at least half the cloud-free
pass rate for the calibrator and echo checks. The largest
mean cloud contribution among these models is 0.015~mag,
about a fifth of the shortfall. Adding the 0.092~mag from
ordinary dust in the same simulations gives
\(H_{0,\rm eq}=70.8\,\hu\).

Increasing the extinction per unit reddening toward
calibrators alone allows two models to approach the SH0ES
value while meeting both criteria in repeated tests.
Ordinary dust supplies about 92\% of the bias in each. Applying the stronger law by host
mass or by host geometry and color dims many Hubble-flow
supernovae as well, canceling most of the bias.
The CSP infrared colors
disfavor the stronger law if both samples share the same
intrinsic color relation. To control for population
differences \cite{martins2026,newman2026early}, we propose comparing
\(B-J\) and \(B-H\) at fixed \(B-V\) for supernovae matched
in galactocentric radius, host stellar mass, disk inclination,
and host color.
Independent estimates of intrinsic color would help
distinguish a change in the extinction law from a
difference in the supernova populations.

\begin{acknowledgments}
This work was supported in part by the \mbox{Natural} \mbox{Science}
Basic Research Plan in Shaanxi Province of China
(Grant No.~\mbox{2026JC-YBQN-0049}) and by the \mbox{High-level}
Talents Program of Xi'an International \mbox{University}
(Grant No.~XAIU202518).
\end{acknowledgments}

\section*{Data availability}
The observational data are available from the sources
cited in the text. We provide the code and simulation
summaries for the cloud tests on
\href{https://github.com/zhouzhihuan858508/residual-extinction/tree/main/residual-extinction}{GitHub}~\cite{residualextinction}.

\section*{AI Use Disclosure}
OpenAI Codex (GPT-6) assisted in cross-checking the calculations.
The authors verified the results through independent computations
and consistency checks.

\appendix
\setcounter{dbltopnumber}{3}
\section{How dust enters the distance fit}
\label{app:replay}

\subsection{Ordinary dust}

Both intrinsic color and dust reddening affect the observed color of
a supernova. For measurement \(i\) we estimate the mean
magnitude shift \(F_i(c)\) at the observed SALT2 color \(c\)
and host stellar mass. The intrinsic color \(c_{\rm I}\)
affects the magnitude through the color--magnitude slope
\(\beta_{\rm I}\), contributing \(\beta_{\rm I}c_{\rm I}\).
Dust adds \(B\)-band extinction \(R_BE\) for reddening
\(E=E(B-V)\geq0\). The errors
in magnitude and color are correlated, so the correction
also includes the mean magnitude error at the
measured color. The intrinsic color \(c_{\rm I}\) follows
a Gaussian with mean \(-0.077\) and width 0.058, while
\(\beta_{\rm I}\) has mean 2.064 and width 0.308.

P23 and WH use gamma distributions for reddening, with
shape parameters of 1 and 3.44, respectively. In each model
we set the scale to reproduce the same mean reddening,
0.110~mag above \(10^{10}M_\odot\) and 0.087~mag at lower masses.

For \(R_B\), P23 uses a Gaussian with mean 3.138 and standard
deviation 1.061 in the higher mass bin and a Gaussian with
mean 4.026 and standard deviation 1.481 in the lower bin.
For calibrators, WH uses a single Gaussian with mean 4.3
and standard deviation 0.4 in both bins.
These parameters describe the distributions before truncation at
\(R_B=1.5\) \cite{popovic2023,wojtak2024}.

An independent set of 2048 catalogs reproduces the
shifts in magnitude bias implied by Table~\ref{tab:ordinary} to within 1.31 combined Monte Carlo
standard errors. In a separate fit to the observed ladder, we replace
the P23 correction for calibrators with WH and update
the calibrator scatter. We evaluate both corrections at
the measured colors without propagating color uncertainties
into their difference. The fit gives
\(H_0=70.20\pm\nobreak 0.96\,\hu\).
Wojtak and Hjorth report \(70.5\pm\nobreak 1.0\,\hu\) \cite{wojtak2024}.

\subsection{Adding a cloud and repeating the fit}

Cloud extinction affects the inferred light-curve shape and color as
well as the peak magnitude. We apply the cloud extinction law to
archived supernova light curves and refit each with SALT2 for
extinctions up to 1.20~mag. We interpolate the changes
in magnitude, color, and stretch for each event. When no direct refit is
available, we use results for other events from the same survey and
the same rung of the ladder. At 0.45~mag, events with direct refits
account for 98\% of the total absolute weight assigned to supernovae
in the fit.

For simulated supernovae, both the distance fit and the cut on
Hubble-flow residuals use \(m_B+0.148 x_1-F_i(c)\). Here \(m_B\) is
the apparent peak magnitude in the \(B\) band, \(x_1\) is
the SALT2 stretch parameter, and 0.148 is the adopted
coefficient in magnitudes per unit stretch. We evaluate
the full P23 correction \(F_i(c)\) at the refitted color. For the Pantheon+ observations, we use the published
bias-corrected magnitudes unless we explicitly reapply P23.

We reapply the available selection cuts using survey efficiencies
and simulations
\cite{kessler2017,brout2022,vincenziselection,dr2ztf,amenouche2025}.
For the Sloan Digital Sky Survey~II and the Panoramic Survey
Telescope and Rapid Response System, we use cadences and
efficiencies from the SNANA simulation library
\cite{kessler2009snana} and the reported
light-curve fit probabilities when available. Beyond the efficiency
grid we use the last tabulated efficiency.

In NGC~1309 and NGC~3021 we use the Cepheid time series
\cite{riess2009optical} to
check whether we can still recover the periods after dimming. In the other hosts we update the photometry
without changing the set of stars. We assume the Cepheid calibration
already accounts for ordinary extinction. The extra clouds leave the
Milky Way and Magellanic Cloud anchors unobscured.

Extinction changes both the measured magnitudes and which
objects enter the fit. To separate these effects, let \(S\) denote the
measurements retained after selection and \(h\) the index
of \(5\log_{10}H_0\) in the fitted parameter vector. The
row vector \(K_S\) gives the change in \(5\log_{10}H_0\)
per unit change in each measurement at fixed \(S\),
\begin{equation}
 K_S=e_h^{\mathsf{T}}(X_S^{\mathsf{T}}C_S^{-1}X_S)^{-1}
                     X_S^{\mathsf{T}}C_S^{-1},
 \label{eq:response_weights}
\end{equation}
where \(X_S\) is the design matrix, \(C_S\) is the
measurement covariance, \(e_h\) is the unit vector along
parameter \(h\), and \(\mathsf T\) denotes transposition. To find
the direct effect of dimming, we apply the weights from the
fit with clouds to the changes in magnitude. To isolate
selection and reweighting, we apply both sets of weights
to the original magnitudes and take the difference.

We keep the sample and stellar photometry fixed and dim
each supernova that meets the cuts in Sec.~\ref{sec:bias}
by 0.025~mag. For the 63 events that meet the host color
cut but lack measured geometry, we use the expected dimming
of \(0.025(171/189)\)~mag (Sec.~\ref{sec:host_geometry}). The calibrators
contribute \(+0.0250\)~mag and the Hubble flow \(-0.0181\)~mag.
Refitting confirms the net bias of 0.0069~mag. Omitting all 64
events without geometry and refitting gives 0.0081~mag.

In the 4096 reference catalogs of Sec.~\ref{sec:ladder} we
correct both populations with P23. After all cuts, the mean
bias is 0.01621~mag for P23 calibrators and 0.11123~mag for WH
calibrators. We take the difference of 0.09502~mag as our
reference contribution from ordinary dust.

Including the selection and fitting bias \(b_0\) would leave
0.0633~mag for clouds to explain. We subtract \(b_0\) as in
Eq.~\eqref{eq:paired_bias}, leaving 0.07948~mag. We use this value in the calculations. The rounded
values in the text give \(0.175-0.095=0.080\)~mag.

\subsection{Cloud models and independent catalogs}
\label{app:grid}

We used 256 catalogs per model to select 256 candidates.
At each \(\mathcal R\) and separately for isolated cores, we
favored models that most often reached the target bias and
passed \(D\) in the same catalog. Among models reaching the
target on average, we kept those with the highest pass rates.
At several pass-rate thresholds we also kept the models
with the largest mean cloud contributions. A fixed set at
\(s=1\) served for comparison. We then tested all 3672 models
on 1024 independent catalogs.

With the reference contribution from ordinary dust, 124 of
the 256 candidates reach \(b_{\rm ref}\) on average. All
124 overpredict the contrast. The lower end of the central
95\% interval for \(G\) exceeds 0.050~mag for all 124 and
0.17~mag for the 14 that meet the pass-rate criterion. Among models that meet both criteria, the same
model gives the largest mean cloud contribution in the
subset and on the full grid.

Ordinary dust contributes 0.09235~mag on average in the
1024 catalogs of Sec.~\ref{sec:cloud_contribution}. With this
lower value, 1673 models reach \(b_{\rm ref}\) on average,
including 113 candidates. None meets both criteria.

For the 256 candidates we assign each calibrator to WH with
probability 0, 0.32, 0.63, or 1 and to P23 otherwise.
The largest allowed mean cloud contribution ranges from
0.014 to 0.015~mag. The 13 models retested in
Sec.~\ref{sec:stronger} each met three conditions in at
least one mixture. They matched the contrast, supplied more
than 0.0136~mag on average, and retained at least 40\% of
the cloud-free pass rate.

\section{Comparing optical and infrared colors}
\label{app:colours}

\subsection{Comparing the two dust populations}

The comparison of optical and infrared colors depends on the
photometric calibration and the assumed spectral model
\cite{grayling2026crosscal,terwel2026reddening}. We predict the
joint distribution of \(B-J\) and \(B-H\) conditional on the
observed optical color, light-curve shape, and host stellar mass. We
integrate the joint density of all three colors over reddening and
\(R_B\), then divide by the marginal density of the optical color.
We include the covariance between \(B-J\) and \(B-H\) arising from
the shared \(B\) measurement.

For the linear dependence of intrinsic \(B-J\) and \(B-H\)
on intrinsic optical color, we assume slopes of 1.45 and
1.60, respectively. We adopt intrinsic optical color dispersions of 0.044~mag
for CSP and 0.058~mag for CfAIR2. The additional scatter in \(B-J\)
and \(B-H\) has standard deviations of 0.087 and 0.112~mag,
respectively, with a correlation of 0.65. We allow
the calibrators to share a common offset in \(B-J\) and
another in \(B-H\). We either fix both offsets at zero or
give them independent Gaussian priors centered on zero, with
a width of 0.04 or 0.30~mag.

For each model, let \(\ell\) be the maximum conditional
log likelihood including Gaussian penalties on nuisance
parameters. We compare the fits using the score
\(\Delta S=2(\ell_{\rm WH}-\ell_{\rm P23})\)
(Table~\ref{tab:colours}). Positive scores favor WH. We refit both
models to each simulated sample. If \(k\) of \(N\) simulations favor
the alternative model at least as strongly as the data do, we
estimate the corresponding tail probability as \((k+1)/(N+1)\). For the
CSP comparison in Table~\ref{tab:colours}, we simulate each
dust population 1024 times with zero offsets, 512 times with
the narrower prior, and 256 times with the broader prior.
With zero offsets, 17 of 1024 WH simulations favor P23 at
least as strongly as the data do. With the narrower prior,
32 of 512 do so.

\begin{table*}[t]
 \caption{\label{tab:colours}Comparison of predicted and observed infrared
colors. In the WH model the calibrator \(R_B\) distribution
is centered on 4.3. The score \(\Delta S\) is twice the difference
in maximized log likelihoods (WH minus P23). Positive values
favor WH. Under P23
we report the probability of a score at least as high as the
observed score. Under WH we report the probability of a score
at least as low. Both estimates include the finite-sample
correction described in the text. \(N_{\rm C}\) and \(N_{\rm F}\)
count distinct calibrators and Hubble-flow supernovae, respectively.
The broad prior has a width of 0.30~mag for each calibrator color
offset. Ellipses indicate cases for which we report only the
observed score.}
\centering\small
\setlength{\tabcolsep}{2.5pt}
\renewcommand{\arraystretch}{1.06}
\begin{tabular*}{\textwidth}{@{\extracolsep{\fill}}lrrrrr@{}}
\tabletop
 & \multicolumn{2}{c}{\tablehead{Supernovae}} &  & \multicolumn{2}{c}{\tablehead{Tail probabilities}} \\
\cmidrule(lr){2-3}\cmidrule(lr){5-6}
\tablehead{Comparison} & \tablehead{$N_{\rm C}$} & \tablehead{$N_{\rm F}$} & \tablehead{$\Delta S$} & \tablehead{P23 upper tail} & \tablehead{WH lower tail} \\
\midrule
CSP, shared intrinsic-color relation & 10 & 17 & $-3.46$ & 0.507 & 0.018 \\
CSP, 0.04-mag prior on color offsets & 10 & 17 & $-2.57$ & 0.476 & 0.064 \\
CSP, broad prior on color offsets & 10 & 17 & $+0.56$ & 0.304 & 0.482 \\
\addlinespace
CfAIR2, all near-peak pairs & 5 & 12 & $-9.21$ & \dots & \dots \\
CfAIR2, excluding SN~2009Y & 4 & 12 & $+1.65$ & 0.097 & 0.716 \\
CfAIR2, excluding SN~2009Y, broad prior & 4 & 12 & $+0.24$ & \dots & \dots \\
CfAIR2, excluding the CSP overlap & 3 & 7 & $+0.48$ & \dots & \dots \\
\tablebottom
\end{tabular*}
\end{table*}

\subsection{Matching the observations in phase}

For CSP we use the peak color from the SuperNovae in
Object Oriented Python (\textsc{SNooPy}) light-curve fitter
\cite{burns2011snoopy}. The
color stretch \(s_{BV}\) is the rest-frame time from \(B\)-band
maximum to the reddest \(B-V\) color, divided by 30 days.
We interpolate the infrared response at the measured
\(s_{BV}\) using the time window around maximum light in
each band \cite{uddin2024,burns2014colors}. We evaluate
Fitzpatrick's infrared extinction ratios at
\(R_V=A_V/E(B-V)=R_B-1\) \cite{fitzpatrick1999}. Outside
the tabulated range we use the nearest infrared ratio while
retaining the optical law. Increasing the number of quadrature nodes
from 20 to 40 changes the scores by at most about 0.002.

For CfAIR2 we use the SALT2 color \(c\) and stretch \(x_1\). We
require observations in both infrared bands on the same night within
five rest-frame days of \(B\)-band maximum. We use the SALT2 peak magnitude
\(m_B\) and the Hsiao spectral template to correct for
phase and for the redshift of the spectrum (\(K\) correction)
in the bands of the Peters Automated Infrared Imaging
Telescope (PAIRITEL) \cite{hsiao2007}. We include the published \(m_B\)--\(c\)
covariance and a template uncertainty of 0.03~mag per band.

Before the five-day cut, seven calibrators and 15 Hubble-flow
supernovae appear in both CfAIR2 and the distance ladder.
Five calibrators and 12 Hubble-flow supernovae remain after
the cut. Excluding SN~2009Y leaves four calibrators and 12
Hubble-flow supernovae, with \(H\) magnitudes from 13.67 to 18.18.
Since the quality of follow-up observations affects which
measurements are published, we simulate the observed sample with its
measured uncertainties \cite{friedman2015}.

To locate SN~2009Y, we register five \(V\)-band images from
Swift's Ultraviolet/Optical Telescope \cite{roming2005uvot} to
Gaia Data Release~3 \cite{gaiamission2016,gaiadr32023} and
subtract a 2011 host template.
The transient has right ascension \(\alpha=220.60235^\circ\)
and declination \(\delta=-17.24633^\circ\). Its position is
\(12.8^{\prime\prime}\) from the fixed photometric center in
Table~1 of Ref.~\cite{friedman2015} and \(11.8^{\prime\prime}\)
from the PAIRITEL chart marker in Fig.~4 of the same paper. In observations three hours
apart, SN~2009Y appears 2.5~mag fainter in the CfAIR2 \(H\)-band
data than in CSP \cite{friedman2015,krisciunas2017csp}. Excluding this event changes the
preference for P23 to a weak preference for WH
(Table~\ref{tab:colours}).
Using the Swift position for SN~2009Y leaves the
geometric group assignments
unchanged throughout the grid in Sec.~\ref{sec:cloud_contribution}.

\section{From dust grains to light echoes in HST images}
\label{app:echo}

\subsection{Extinction and scattering by the same grains}

\begin{table*}[t]
\caption{\label{tab:image_family}Light-echo limits for dust 800~pc in front of
each supernova. We list the HST program identifier (ID),
visit number, and start time of each visit as a Modified
Julian Date (MJD). Both visits use the F555W filter except
for SN~2005df (both F606W) and SN~2012fr (F606W, then F555W).
The earlier image of SN~2012fr predates the explosion.
For each supernova, the signed amplitude \(a\), local scatter \(s\), and limit \(L\)
are in units of the signal from a uniform layer with
\(A_V=0.17642\)~mag. The layer reaches the limit at
\(A_{\rm eq}=L A_V\). The ratio compares the required mean extinction
per encounter (0.162~mag) with \(A_{\rm eq}\). The last three
columns give the predicted signal in units of \(L\)
for a centered cloud of the indicated width with
\(A_0=0.17642\)~mag.}
\centering\small
\setlength{\tabcolsep}{1.7pt}
\renewcommand{\arraystretch}{1.06}
\begin{tabular*}{\textwidth}{@{\extracolsep{\fill}}llrlrrrrrrrr@{}}
\tabletop
 & \multicolumn{2}{c}{\tablehead{Earlier image}} & \multicolumn{2}{c}{\tablehead{Later image}} &
\multicolumn{4}{c}{\tablehead{Uniform layer and image limits}} & \multicolumn{3}{c}{\tablehead{Cloud signal / limit}} \\
\cmidrule(lr){2-3}\cmidrule(lr){4-5}\cmidrule(lr){6-9}\cmidrule(lr){10-12}
\tablehead{Supernova} & \tablehead{ID/visit} & \tablehead{MJD} & \tablehead{ID/visit} & \tablehead{MJD} &
\tablehead{\(a\pm s\)} & \tablehead{\(L\)} & \tablehead{\(A_{\rm eq}\) (mag)} & \tablehead{Ratio} & \tablehead{8~pc} & \tablehead{12~pc} & \tablehead{16~pc} \\
\midrule
SN~1994ae & 9351/11 & 52729.511 & 10802/89 & 54068.233 & \(+0.016\pm0.011\) & 0.081 & 0.0142 & 11.4 & 0.000 & 0.000 & 0.003 \\
SN~1998aq & 8100/01 & 51623.472 & 10802/88 & 54100.947 & \(-0.019\pm0.006\) & 0.063 & 0.0112 & 14.5 & 0.012 & 0.614 & 2.386 \\
SN~2002fk & 10497/01 & 53588.653 & 17907/04 & 60975.951 & \(-0.007\pm0.018\) & 0.451 & 0.0797 & 2.0 & 0.000 & 0.018 & 0.141 \\
SN~2005df & 14253/01 & 57325.732 & 17743/04 & 60960.733 & \(+0.001\pm0.016\) & 0.099 & 0.0175 & 9.3 & 0.000 & 0.000 & 0.000 \\
SN~2012fr & 8597/83 & 51976.336 & 15654/09 & 58684.894 & \(-0.009\pm0.014\) & 0.086 & 0.0151 & 10.7 & 0.000 & 0.000 & 0.021 \\
\tablebottom
\end{tabular*}
\end{table*}

We set the reference extinction using a simple screen model.
We center a gray screen of radius 1~kpc on each of the 42
calibrators and hold the sample and ladder weights fixed. The screens also dim ten Cepheids. Where gas data are available, we
bound the mean extinction across each screen using the
estimated gas mass in the aperture and an upper limit
on the dust-to-gas mass ratio. Only the screen in Messier 101
reaches this bound, limiting the extinction toward SN~2011fe
to 0.14289~mag. An \mbox{8-pc} cloud can produce a larger dust
column along a single sightline.

With 0.17642~mag of extinction in each of the other 41 screens,
the calibrators contribute 0.17497~mag and the Cepheids
\(-0.00047\)~mag. Their sum is \(b_{\rm ref}\). We use
0.17642~mag as the reference peak extinction and compute
the bias of each cloud model separately.
For centered clouds with this peak extinction,
Table~\ref{tab:image_family} compares the predicted echoes with
the limits from five pairs of HST images
(Appendix~\ref{app:echo_limits}).

The same grains that attenuate the direct light also scatter light
into the echo. We calculate extinction by spherical grains
from the absorption and scattering efficiencies of Laor and
Draine~\cite{laordraine1993}. The
dust mass in each logarithmic bin of grain radius \(a\)
is proportional to
\(\exp[-(\ln(a/a_m))^2/(2s_a^2)]\). The distribution peaks
at \(a_m=1.035\,\mu\mathrm{m}\) and has a width
\(s_a=0.70\) in \(\ln a\). We include radii from 0.1585
to \(10\,\mu\mathrm{m}\). The mixture is 70\%
graphite and 30\% silicate by mass, with densities of 2.26 and
\(3.3\,\mathrm{g\,cm^{-3}}\), respectively. Its mass extinction
coefficient is \(\kappa_V=9358\,\mathrm{cm^2\,g^{-1}}\). The dust
mass of an untruncated Gaussian cloud is therefore
\(2\pi\sigma_{\rm cl}^2 A_0/[(2.5/\ln 10)\kappa_V]\),
where \(2.5/\ln 10\) converts optical depth to magnitudes.

We integrate the transmitted spectrum over each filter response to
obtain the extinction in that band. For the angular distribution of
scattered light, we compute differential Mie scattering cross
sections using Draine's complex refractive indices
\cite{draine2003dielectric} and average the cross sections per
unit mass over the grain mass fractions. The parallel and perpendicular
graphite components carry weights of one third and two thirds,
respectively. Table~\ref{tab:grain} gives the resulting optical
properties at selected wavelengths.

\begin{table*}[t]
\begin{minipage}[t]{0.483\textwidth}\vspace{0pt}
 \caption{\label{tab:grain}Monochromatic extinction and scattering properties
of the grain mixture. Here \(\lambda\) is the wavelength,
\(A_\lambda/A_V\) is the extinction relative to that at
\(0.55\,\mu\mathrm{m}\), and \(\langle\cos\theta\rangle\)
is the mean cosine of the scattering angle \(\theta\). Extinction integrated over a filter also depends
on the source spectrum.}
\centering\small
\setlength{\tabcolsep}{1.5pt}
\renewcommand{\arraystretch}{1.06}
\begin{tabular*}{\linewidth}{@{\extracolsep{\fill}}rrrr@{}}
\tabletop
\tablehead{\(\lambda\) (\(\mu\mathrm{m}\))} & \tablehead{\(A_\lambda/A_V\)} & \tablehead{Albedo} & \tablehead{\(\langle\cos\theta\rangle\)} \\
\midrule
0.44 & 0.971 & 0.610 & 0.757 \\
0.55 & 1.000 & 0.611 & 0.737 \\
0.80 & 1.056 & 0.638 & 0.672 \\
1.25 & 1.097 & 0.689 & 0.572 \\
1.62 & 1.083 & 0.710 & 0.518 \\
2.20 & 1.017 & 0.721 & 0.458 \\
4.44 & 0.664 & 0.695 & 0.311 \\
\tablebottom
\end{tabular*}
\end{minipage}\hfill
\begin{minipage}[t]{0.483\textwidth}\vspace{0pt}
\caption{\label{tab:injections}Artificial echoes around SN~1998aq from clouds
centered on the sightline with \(A_V=0.17642\)~mag. Here \(\sigma_{\rm cl}\) is the
Gaussian width of the cloud and \(z_\ell\) is its distance in
front of the supernova. Both amplitudes
are in units of the limit derived from the original images. The
last column gives the total amplitude measured after injection,
including the local background.}
\centering\small
\setlength{\tabcolsep}{1.5pt}
\renewcommand{\arraystretch}{1.06}
\begin{tabular*}{\linewidth}{@{\extracolsep{\fill}}rrrr@{}}
\tabletop
\tablehead{\(\sigma_{\rm cl}\) (pc)} & \tablehead{\(z_\ell\) (pc)} & \tablehead{Prediction} & \tablehead{After injection} \\
\midrule
8 & 800 & \(0.012\) & \(-0.284\) \\
12 & 800 & \(0.614\) & \(0.252\) \\
16 & 800 & \(2.386\) & \(1.700\) \\
16 & 100 & \(28.991\) & \(20.556\) \\
16 & 2000 & \(0.069\) & \(-0.202\) \\
\tablebottom
\end{tabular*}
\end{minipage}
\end{table*}

\subsection{Setting a limit from two images}

\label{app:echo_limits}For each supernova \(j\), we register the two
images in Table~\ref{tab:image_family} and match their point-spread
functions before subtracting the earlier image from the
later one. We predict
the echo from a uniform layer with \(A_V=0.17642\)~mag in
the filter used at each visit. The difference between the
two predictions gives the echo template. We remove the local
background and the component proportional to the earlier
image before fitting the signed template amplitude.
We express all amplitudes in units of the predicted signal
from the uniform layer. We correct the illuminating
flux for extinction along the direct sightline. For off-center
clouds we sample 32 equally spaced azimuths, keeping the same
random draws as we vary extinction and displacement.

We repeat the measurement at 50 blank positions on a
\(1.3^{\prime\prime}\) grid between \(2.6^{\prime\prime}\) and
\(5.8^{\prime\prime}\) from the supernova. We subtract the median blank
amplitude from the fitted amplitude at the supernova to
obtain \(a_j^{\rm obs}\). For the local scatter \(s_j\)
we take the larger of the scaled median absolute deviation
and half the width of the central 68\% interval at the
blank positions. We define the image limit \(L_j\) by
\begin{equation}
 L_j=\max(0,a_j^{\rm obs})+4s_j-\min(0,a_{j,\min}^{\rm blank}),
\end{equation}
where \(a_{j,\min}^{\rm blank}\) is the most negative blank
measurement relative to the median. The last term allows for a
downward background fluctuation that could conceal an echo.

We add independent Gaussian noise of width \(s_j\) to each
prediction. To account for uncertainty in the illumination, we
multiply the illuminating flux at all sites by a common factor drawn
from a Gaussian of mean 1 and width 0.10, clipped to \([0.8,1.2]\).
The joint checks use all five image limits at 800~pc.
For Fig.~\ref{fig:echo_columns} we omit sightlines where
the echo cannot be resolved after removing the background
and the central point source. This leaves two sightlines
at 10~pc, three at 25~pc, four at 50~pc, and all five
at every tested distance from 100~pc onward.

For SN~2007af, we average the displaced Gaussian profile around the
observed outer ring \cite{echopaper}. We correct for extinction along the direct
sightline and assume that all scattered light escapes. Even then,
the predicted signal from every isolated \mbox{8-pc} cloud tested
at 800~pc is below 1.6\% of the limit for the outer ring.

We inject artificial echoes into the HST images of SN~1998aq.
For \(\sigma_{\rm cl}=16\)~pc and \(z_\ell=800\)~pc, the
recovered increase in amplitude is \(\vTenRecoveryRange\) times
the predicted increase across 21 image reductions. Table~\ref{tab:injections} gives the total amplitude,
including the local background, for five cloud configurations.

\section{The effect of a peak magnitude cut}
\label{app:archives}

The 503 CATS150 entries represent 499 distinct transients.
We match entries by name to the December 5, 2026 snapshot
of the Transient Name Server. The classified sample
includes only events with a positional match within
3~arcsec, a recorded spectrum, a normal Type Ia classification
in both catalogs, and a host redshift \(0.0233\leq z\leq0.0331\).
We apply the \mbox{18.5-mag} cut to each event's brightest
recorded optical magnitude before and after dimming.

For this magnitude-cut estimate, \(f\) denotes the fraction
of each sample obscured before selection. We assume equal
weights and the same extinction \(A\) in magnitudes for
every obscured supernova. If the cut leaves the calibrators unchanged, the bias
depends on how much it reduces the fraction of obscured
Hubble-flow supernovae. Let \(r_{\rm ret}\) be the probability
of retaining an obscured Hubble-flow supernova divided by
the probability of retaining an unobscured one. The fraction
of Hubble-flow supernovae still obscured in the selected
sample is \(q=fr_{\rm ret}/(1-f+fr_{\rm ret})\). For
\(0<r_{\rm ret}\leq1\), the largest difference in mean
dimming over all initial fractions \(0\leq f\leq1\) is
\begin{equation}
 \max_f A(f-q)=A\frac{1-\sqrt{r_{\rm ret}}}{1+\sqrt{r_{\rm ret}}} .
\end{equation}
Of the 57 classified events initially meeting the cut, 55
remain after dimming by 0.176~mag and 53 after dimming by
0.45~mag. Allowing for a rounding uncertainty of 0.05~mag in the
peak magnitudes, we could lose three unclassified events
at 0.176~mag and four at 0.45~mag. To bound the
bias, we count all of these events as lost Type Ia supernovae.
The minimum retention ratios are then \(55/60=0.917\) and
\(53/61=0.869\). The corresponding maximum biases are 0.0038
and 0.016~mag. The magnitude cut alone does not constrain
how many supernovae go undetected or how extinction
affects the probability of obtaining a Cepheid distance.

\section{From host positions to cloud encounters}
\label{app:disk}

\subsection{A disk model for the encounter probability}

We measure the projected offset of each supernova from
its host center. The April 24, 2026 release of \mbox{NED-LVS}
provides galaxy centers, position angles, calibrated angular
diameters (\texttt{Diam}), and minor-to-major axis ratios
\(u\) \cite{ned2026lvs,cook2023ned}. Let \(x_\parallel\)
and \(x_\perp\) denote angular offsets along the major and
minor axes, respectively. We compute the elliptical radius
\(R=[x_\parallel^2+(x_\perp/u)^2]^{1/2}\) and normalize it
by the angular semimajor axis \(R_{\rm cat}=\texttt{Diam}/2\).
We require valid centers and position angles, diameters of
3 to 10\,000~arcsec, \(0.07\le u\le1\), and a clear diameter
quality flag (\texttt{Diam\_qual}).

In the disk model, a sightline is more likely to intersect a
cloud near the host center or along a longer path through an
inclined disk. We adopt a radial scale of \(R_{\rm cat}/3\) and
limit the increase in path length to a factor of five. The dimensionless
factor \(g\) combines these two effects. We model the
encounter probability \(p_{\rm hit}\) along each sightline as
\begin{equation}
 g=\frac{\exp(-3R/R_{\rm cat})}{\max(u,0.2)},\qquad
 p_{\rm hit}=1-\exp(-\eta g),
\end{equation}
where the normalization \(\eta=\vThirteenDiskCoverScale\)
sets the mean encounter probability to 0.5 over sightlines
with measured geometry. The means for
calibrators and Hubble-flow supernovae are 0.508 and 0.499.
In this model we assign a probability of 0.5 to the 64
Hubble-flow supernovae without measured geometry.

To set the rates in Fig.~\ref{fig:responses}, we first
maximize the bias from a continuous dust layer while
limiting the number of supernovae lost to survey selection.
This gives an encounter probability for each host. With
these probabilities, centered \mbox{16-pc} clouds obscure 79.5\%
of calibrators and 36.0\% of Hubble-flow supernovae before
selection. We round these rates to 80\% and 36\% for the
\mbox{8-pc} clouds.

\subsection{Choosing a geometric boundary at fixed weights}

At fixed selection and weights, \(K_i\) is the change in the
fitted bias per magnitude of dimming of supernova \(i\). It
is the sum of the entries of \(K_S\) in
Eq.~\eqref{eq:response_weights} for all measurements of that
supernova. Let \(p_i\) be its probability of encountering a cloud
and \(\overline A\) the mean extinction per crossing.
The expected contribution from all supernovae is
\(\overline A\sum_i K_i p_i\).

If \(p_i\) increases monotonically with \(g\), a single threshold
on \(g\) maximizes this contribution. To see why,
draw a threshold uniformly on \([0,1]\) and select every
supernova whose \(p_i\) exceeds it. This selects supernova
\(i\) with probability \(p_i\). Each draw defines a cut on
\(g\), so the average bias cannot exceed the bias from the
best single cut.

We next let the radial boundary vary with axis ratio
[Figs.~\ref{fig:columns}(a) and~\ref{fig:columns}(b)]. At each inclination we include all
supernovae within a limiting normalized radius. This radius
can increase or stay the same as the inclination increases. To maximize the sum
of the signed weights, we solve a minimum-cut problem in
which the source and sink capacities encode the weights
and directed edges of large capacity enforce this ordering.

For hosts with unknown geometry we choose the assignments
that maximize the bias. The best cut on \(g\) then gives a
bias of \(0.3019\overline A\). Allowing the radial boundary
to vary with axis ratio raises this to \(0.4915\overline A\).

The geometric cut in Fig.~\ref{fig:columns}(b) includes
151 of 174 Hubble-flow supernovae. We use the NED-LVS
color flag (\texttt{ET\_flag}) to exclude hosts whose star
formation rates may be overestimated. The flag applies to
28 Hubble-flow supernovae, including one without measured
geometry. Of the 151 inside the boundary, 128 still qualify.

Using the more precise coordinates in the Pantheon+
redshift table adds one supernova (catalog entry 20084) to
the selected group. Using the rounded positions
of Fig.~\ref{fig:columns}(b) instead changes the observed
Hubble-flow contrast from \(0.025\pm\nobreak 0.020\) to
\(0.024\pm\nobreak 0.020\)~mag.

\subsection{Where each cloud lies}
\label{app:positions}

For random crossings we draw the cloud center uniformly
over a disk of radius 19.2~pc around the supernova sightline.
We use this radius, where the reference profile falls to
0.01~mag, for all peak extinctions. NGC~4258 has no calibrating supernova, so we
draw the cloud center relative to the median Cepheid position.
Within each catalog we keep the cloud center fixed across
crossing distributions. This isolated cloud contributes
zero to the bias.
In the four hosts with multiple calibrators, we sum the
extinction along each sightline.
The closest calibrator pair is 2.32~kpc apart.

For each host that meets the color cut, we use its axis
ratio to find the limiting radius on the boundary shown
in Fig.~\ref{fig:columns}(a). These two quantities define
an ellipse. We place
a triangular lattice with spacing \(2R_{\rm cl}\) in a plane
800~pc in front of the supernovae. We shift and rotate the
lattice at random and place a cloud at each lattice point
inside the ellipse. For a Gaussian width of 8~pc and an outer
radius \(R_{\rm cl}\) of either 8 or 19.2~pc, the clouds cover
\(\pi/(2\sqrt{3})=0.907\) of the interior. For randomly placed cores, we match both the covering
fraction and the mean extinction of the packed cores.
At the same covering fraction, overlaps raise the mean
number of crossings to 2.37 per sightline. We therefore
lower the peak extinction per core from 0.20 to 0.0764~mag
and add the extinctions along each sightline.

We use the same clouds for supernovae, Cepheids, and echoes.
We keep the observed sky positions of Cepheids in the hosts
and NGC~4258. We draw their heights above or below the
supernova plane from a two-sided exponential distribution
with scale height 100~pc. This places 99.98\% of the Cepheids
behind the layer.

\subsection{Calibrating the residual scatter}
\label{app:column_controls}

For catalogs without clouds, multiplying the fluctuations
about the mean simulated calibrator magnitudes by 0.85
reproduces the observed weighted RMS and largest positive
residual. We apply the same factor to catalogs with clouds.
We leave the colors, dust signals, and fitting covariance
unchanged. Since both statistics enter \(D\), we measure
the control pass rate in independent cloud-free catalogs.

For isolated \mbox{0.20-mag} cores, scaling raises the number passing
\(D\) from 102 to 217 out of 1024. Their median dust bias changes
from 0.176 to 0.174~mag. For the 1\% layer with \(s=1\) in
Fig.~\ref{fig:alignment}, the relative pass rate is \(542/883=0.614\)
with the original scatter and \(1119/1832=0.611\) after scaling.

For the 19 models that reach \(b_{\rm ref}\) and match
the observed contrast (Sec.~\ref{sec:cloud_contribution}), we
restore the original scatter in the same 1024 catalogs.
No catalog passes both residual checks for any of these
models. We repeat this test for the model that gives the
largest mean cloud contribution while meeting both criteria.
Its relative pass rate is \(57/107\) with the original scatter
and \(115/223\) after scaling. In both cases the mean cloud
contribution rounds to 0.015~mag.

\subsection{Sightlines without host measurements}
\label{app:missing_geometry}
\widowpenalty=10000

Of the 64 Hubble-flow supernovae without measured
host geometry, only three have positive direct weights.
Assigning clouds only to these three maximizes the bias
at fixed weights. If each of the 63 unflagged events instead
has a 50\% chance of obscuration, the expected number of
obscured Hubble-flow supernovae rises from 131 to 159.5.
The bias falls from \(0.4915\overline A\) to
\(0.3720\overline A\).

We repeat selection and refit the ladder with the same
host cuts and random draws. The mean cloud contribution
falls by 0.0150~mag for random crossings (\(A_0=0.42\)~mag)
and 0.0184~mag for core crossings (\(A_0=0.20\)~mag).
Among catalogs passing \(D\), the means are 0.0533~mag
(21 catalogs) and 0.0627~mag (219 catalogs), respectively.
\bibliography{references}

@article{riess2022,
  author = {Riess, Adam G. and others},
  title = {{A Comprehensive Measurement of the Local Value of the Hubble Constant with 1 km s$^{-1}$ Mpc$^{-1}$ Uncertainty from the Hubble Space Telescope and the SH0ES Team}},
  journal = {Astrophys. J. Lett.},
  volume = {934},
  pages = {L7},
  year = {2022},
  doi = {10.3847/2041-8213/ac5c5b},
}

@article{mortsell2022,
  author = {M{\"o}rtsell, E. and Goobar, A. and Johansson, J. and Dhawan, S.},
  title = {{Sensitivity of the Hubble Constant Determination to Cepheid Calibration}},
  journal = {Astrophys. J.},
  volume = {933},
  pages = {212},
  year = {2022},
  doi = {10.3847/1538-4357/ac756e},
}

@incollection{broutriess2024,
  author = {Brout, Dillon and Riess, Adam},
  title = {The Impact of Dust on {Cepheid} and {Type Ia} Supernova Distances},
  editor = {Di Valentino, Eleonora and Brout, Dillon},
  booktitle = {The Hubble Constant Tension},
  publisher = {Springer},
  address = {Singapore},
  pages = {363--383},
  year = {2024},
  doi = {10.1007/978-981-99-0177-7_19},
}

@article{planck2020,
  author = {{Planck Collaboration}},
  title = {{Planck 2018 results. VI. Cosmological parameters}},
  journal = {Astron. Astrophys.},
  volume = {641},
  pages = {A6},
  year = {2020},
  doi = {10.1051/0004-6361/201833910},
}

@article{scolnic2022,
  author = {Scolnic, Dan and others},
  title = {{The Pantheon+ Analysis: The Full Data Set and Light-curve Release}},
  journal = {Astrophys. J.},
  volume = {938},
  pages = {113},
  year = {2022},
  doi = {10.3847/1538-4357/ac8b7a},
}

@article{brout2022,
  author = {Brout, Dillon and Scolnic, Dan and Popovic, Brodie and Riess, Adam G. and Carr, Anthony and others},
  title = {{The Pantheon+ Analysis: Cosmological Constraints}},
  journal = {Astrophys. J.},
  volume = {938},
  pages = {110},
  year = {2022},
  doi = {10.3847/1538-4357/ac8e04},
}

@article{phillips1993,
  author = {Phillips, M. M.},
  title = {{The Absolute Magnitudes of {Type Ia} Supernovae}},
  journal = {Astrophys. J.},
  volume = {413},
  pages = {L105},
  year = {1993},
  doi = {10.1086/186970},
}

@article{riess1996,
  author = {Riess, A. G. and Press, W. H. and Kirshner, R. P.},
  title = {{A Precise Distance Indicator: {Type Ia} Supernova Multicolor Light-Curve Shapes}},
  journal = {Astrophys. J.},
  volume = {473},
  pages = {88},
  year = {1996},
  doi = {10.1086/178129},
}

@article{tripp1998,
  author = {Tripp, Robert},
  title = {{A two-parameter luminosity correction for {Type Ia} supernovae}},
  journal = {Astron. Astrophys.},
  volume = {331},
  pages = {815--820},
  year = {1998},
  url = {https://ui.adsabs.harvard.edu/abs/1998A%26A...331..815T},
}

@article{guy2007,
  author = {Guy, J. and Astier, P. and Baumont, S. and Hardin, D. and Pain, R. and others},
  title = {{SALT2: using distant supernovae to improve the use of {Type Ia} supernovae as distance indicators}},
  journal = {Astron. Astrophys.},
  volume = {466},
  pages = {11--21},
  year = {2007},
  doi = {10.1051/0004-6361:20066930},
}

@article{rigault2015local,
  author = {Rigault, M. and others},
  title = {{Confirmation of a Star Formation Bias in {Type Ia} Supernova Distances and Its Effect on the Measurement of the Hubble Constant}},
  journal = {Astrophys. J.},
  volume = {802},
  pages = {20},
  year = {2015},
  doi = {10.1088/0004-637X/802/1/20},
}

@article{jones2018local,
  author = {Jones, D. O. and Riess, A. G. and Scolnic, D. M. and Pan, Y.-C. and Johnson, E. and others},
  title = {{Should {Type Ia} Supernova Distances Be Corrected for Their Local Environments?}},
  journal = {Astrophys. J.},
  volume = {867},
  pages = {108},
  year = {2018},
  doi = {10.3847/1538-4357/aae2b9},
}

@article{kelly2010,
  author = {Kelly, P. L. and Hicken, M. and Burke, D. L. and Mandel, K. S. and Kirshner, R. P.},
  title = {{Hubble Residuals of Nearby {Type Ia} Supernovae Are Correlated with Host Galaxy Masses}},
  journal = {Astrophys. J.},
  volume = {715},
  pages = {743--756},
  year = {2010},
  doi = {10.1088/0004-637X/715/2/743},
}

@article{sullivan2010,
  author = {Sullivan, M. and others},
  title = {{The dependence of {Type Ia} Supernovae luminosities on their host galaxies}},
  journal = {Mon. Not. R. Astron. Soc.},
  volume = {406},
  pages = {782--802},
  year = {2010},
  doi = {10.1111/j.1365-2966.2010.16731.x},
}

@article{ztfstep2025,
  author = {Ginolin, M. and others},
  title = {{ZTF SN Ia DR2: Environmental dependencies of stretch and luminosity for a volume-limited sample of 1000 {Type Ia} supernovae}},
  journal = {Astron. Astrophys.},
  volume = {695},
  pages = {A140},
  year = {2025},
  doi = {10.1051/0004-6361/202450378},
}

@article{rigault2020,
  author = {Rigault, M. and others},
  title = {{Strong dependence of {Type Ia} supernova standardization on the local specific star formation rate}},
  journal = {Astron. Astrophys.},
  volume = {644},
  pages = {A176},
  year = {2020},
  doi = {10.1051/0004-6361/201730404},
}

@article{jones2015,
  author = {Jones, D. O. and Riess, A. G. and Scolnic, D. M.},
  title = {{Reconsidering the Effects of Local Star Formation on {Type Ia} Supernova Cosmology}},
  journal = {Astrophys. J.},
  volume = {812},
  pages = {31},
  year = {2015},
  doi = {10.1088/0004-637X/812/1/31},
}

@article{toy2025radius,
  author = {Toy, M. and Wiseman, P. and Sullivan, M. and others},
  title = {{Reduction of the {Type Ia} supernova host galaxy step in the outer regions of galaxies}},
  journal = {Mon. Not. R. Astron. Soc.},
  volume = {538},
  pages = {181--197},
  year = {2025},
  doi = {10.1093/mnras/staf248},
}

@article{ginolin2025,
  author = {Ginolin, M. and Rigault, M. and Copin, Y. and Popovic, B. and Dimitriadis, G. and others},
  title = {{ZTF SN Ia DR2: Colour standardisation of {Type Ia} supernovae and its dependence on the environment}},
  journal = {Astron. Astrophys.},
  volume = {694},
  pages = {A4},
  year = {2025},
  doi = {10.1051/0004-6361/202450943},
}

@article{bayesnztf2026,
  author = {Ginolin, Madeleine and Grayling, Matthew and Mandel, Kaisey S and Autenrieth, Maximilian and Boyd, Benjamin M and Do, Aaron and Kelsey, Lisa and O'Callaghan, Matthew},
  title = {{On the origin of the environmental dependence of SN Ia magnitudes: a BayeSN view of the ZTF SN Ia DR2}},
  journal = {Mon. Not. R. Astron. Soc.},
  volume = {552},
  pages = {stag1785},
  year = {2026},
  doi = {10.1093/mnras/stag1785},
}

@article{murakamiscolnic2025,
  author = {Murakami, Yukei S. and Scolnic, Daniel},
  title = {{Reassessing the ZTF Volume-limited {Type Ia} Supernova Sample and Its Implications for Continuous, Dust-dependent Models of Intrinsic Scatter}},
  journal = {Astrophys. J.},
  volume = {995},
  pages = {62},
  year = {2025},
  doi = {10.3847/1538-4357/ae122d},
}

@article{mandel2017,
  author = {Mandel, K. S. and Scolnic, D. M. and Shariff, H. and Foley, R. J. and Kirshner, R. P.},
  title = {{The {Type Ia} Supernova Color--Magnitude Relation and Host Galaxy Dust: A Simple Hierarchical Bayesian Model}},
  journal = {Astrophys. J.},
  volume = {842},
  pages = {93},
  year = {2017},
  doi = {10.3847/1538-4357/aa6038},
}

@article{brout2021,
  author = {Brout, Dillon and Scolnic, Dan},
  title = {{It's Dust: Solving the Mysteries of the Intrinsic Scatter and Host-galaxy Dependence of Standardized {Type Ia} Supernova Brightnesses}},
  journal = {Astrophys. J.},
  volume = {909},
  pages = {26},
  year = {2021},
  doi = {10.3847/1538-4357/abd69b},
}

@article{mandel2022,
  author = {Mandel, Kaisey S. and Thorp, Stephen and Narayan, Gautham and Friedman, Andrew S. and Avelino, Arturo},
  title = {{A hierarchical Bayesian SED model for {Type Ia} supernovae in the optical to near-infrared}},
  journal = {Mon. Not. R. Astron. Soc.},
  volume = {510},
  pages = {3939--3966},
  year = {2022},
  doi = {10.1093/mnras/stab3496},
}

@article{popovic2023,
  author = {Popovic, Brodie and Brout, Dillon and Kessler, Richard and Scolnic, Dan},
  title = {{The Pantheon+ Analysis: Forward Modeling the Dust and Intrinsic Color Distributions of {Type Ia} Supernovae, and Quantifying Their Impact on Cosmological Inferences}},
  journal = {Astrophys. J.},
  volume = {945},
  pages = {84},
  year = {2023},
  doi = {10.3847/1538-4357/aca273},
}

@article{wojtak2022,
  author = {Wojtak, Rados{\l}aw and Hjorth, Jens},
  title = {{Intrinsic tension in the supernova sector of the local Hubble constant measurement and its implications}},
  journal = {Mon. Not. R. Astron. Soc.},
  volume = {515},
  pages = {2790--2799},
  year = {2022},
  doi = {10.1093/mnras/stac1878},
}

@article{wojtak2024,
  author = {Wojtak, Rados{\l}aw and Hjorth, Jens},
  title = {{Consistent extinction model for {Type Ia} supernovae in Cepheid-based calibration galaxies and its impact on $H_0$}},
  journal = {Mon. Not. R. Astron. Soc.},
  volume = {533},
  pages = {2319--2334},
  year = {2024},
  doi = {10.1093/mnras/stae1977},
}

@article{wojtak2025,
  author = {Wojtak, Rados{\l}aw and Hjorth, Jens},
  title = {{Stretch to stretch, dust to dust: Lower-value local $H_0$ measurements from the two-population modelling of {Type Ia} supernovae}},
  journal = {Astron. Astrophys.},
  volume = {702},
  pages = {A176},
  year = {2025},
  doi = {10.1051/0004-6361/202556288},
}

@article{amanullah2015,
  author = {Amanullah, R. and others},
  title = {{Diversity in extinction laws of {Type Ia} supernovae measured between 0.2 and 2\,$\mu$m}},
  journal = {Mon. Not. R. Astron. Soc.},
  volume = {453},
  pages = {3300--3328},
  year = {2015},
  doi = {10.1093/mnras/stv1505},
}

@article{thorp2022,
  author = {Thorp, Stephen and Mandel, Kaisey S},
  title = {{Constraining the SN Ia host galaxy dust law distribution and mass step: hierarchical BayeSN analysis of optical and near-infrared light curves}},
  journal = {Mon. Not. R. Astron. Soc.},
  volume = {517},
  pages = {2360--2382},
  year = {2022},
  doi = {10.1093/mnras/stac2714},
}

@article{ward2023,
  author = {Ward, Sam M and Dhawan, Suhail and Mandel, Kaisey S and Grayling, Matthew and Thorp, Stephen},
  title = {{Bird-Snack: Bayesian inference of dust law $R_V$ distributions using SN Ia apparent colours at peak}},
  journal = {Mon. Not. R. Astron. Soc.},
  volume = {526},
  pages = {5715--5734},
  year = {2023},
  doi = {10.1093/mnras/stad3159},
}

@article{pagani2010coreshine,
  author = {Pagani, Laurent and Steinacker, Jürgen and Bacmann, Aurore and Stutz, Amelia and Henning, Thomas},
  title = {{The Ubiquity of Micrometer-Sized Dust Grains in the Dense Interstellar Medium}},
  journal = {Science},
  volume = {329},
  pages = {1622--1624},
  year = {2010},
  doi = {10.1126/science.1193211},
}

@article{dartois2024grain,
  author = {Dartois, E. and Noble, J. A. and Caselli, P. and Fraser, H. J. and Jim{\'e}nez-Serra, I. and others},
  title = {{Spectroscopic sizing of interstellar icy grains with JWST}},
  journal = {Nat. Astron.},
  volume = {8},
  pages = {359--367},
  year = {2024},
  doi = {10.1038/s41550-023-02155-x},
}

@article{aguirre1999,
  author = {Aguirre, Anthony},
  title = {{Intergalactic Dust and Observations of {Type Ia} Supernovae}},
  journal = {Astrophys. J.},
  volume = {525},
  pages = {583--593},
  year = {1999},
  doi = {10.1086/307945},
}

@article{weingartner2001,
  author = {Weingartner, Joseph C. and Draine, B. T.},
  title = {{Dust Grain--Size Distributions and Extinction in the Milky Way, Large Magellanic Cloud, and Small Magellanic Cloud}},
  journal = {Astrophys. J.},
  volume = {548},
  pages = {296--309},
  year = {2001},
  doi = {10.1086/318651},
}

@article{draine2003,
  author = {Draine, B. T.},
  title = {{Interstellar Dust Grains}},
  journal = {Annu. Rev. Astron. Astrophys.},
  volume = {41},
  pages = {241--289},
  year = {2003},
  doi = {10.1146/annurev.astro.41.011802.094840},
}

@article{patat2005,
  author = {Patat, Ferdinando},
  title = {{Reflections on reflexions -- I. Light echoes in {Type Ia} supernovae}},
  journal = {Mon. Not. R. Astron. Soc.},
  volume = {357},
  pages = {1161--1177},
  year = {2005},
  doi = {10.1111/j.1365-2966.2005.08568.x},
}

@article{wang2008echo,
  author = {Wang, Xiaofeng and Li, Weidong and Filippenko, Alexei V. and Foley, Ryan J. and Smith, Nathan and Wang, Lifan},
  title = {{The Detection of a Light Echo from the {Type Ia} Supernova 2006X in M100}},
  journal = {Astrophys. J.},
  volume = {677},
  pages = {1060--1068},
  year = {2008},
  doi = {10.1086/529070},
}

@article{echopaper,
  author = {Drozdov, D. and Leising, M. D. and Milne, P. A. and Pearcy, J. and Riess, A. G. and Macri, L. M. and Bryngelson, G. L. and Garnavich, P. M.},
  title = {{Detection of a Light Echo from the Otherwise Normal SN 2007af}},
  journal = {Astrophys. J.},
  volume = {805},
  pages = {71},
  year = {2015},
  doi = {10.1088/0004-637x/805/1/71},
}

@article{yang2017echo,
  author = {Yang, Yi and Wang, Lifan and Baade, Dietrich and Brown, Peter J. and Cracraft, Misty and others},
  title = {{Interstellar-medium Mapping in M82 through Light Echoes around Supernova 2014J}},
  journal = {Astrophys. J.},
  volume = {834},
  pages = {60},
  year = {2017},
  doi = {10.3847/1538-4357/834/1/60},
}

@article{popovic2024,
  author = {Popovic, B and Wiseman, P and Sullivan, M and Smith, M and Gonz{\'{a}}lez-Gait{\'{a}}n, S and others},
  title = {{Modelling the impact of host galaxy dust on {Type Ia} supernova distance measurements}},
  journal = {Mon. Not. R. Astron. Soc.},
  volume = {534},
  pages = {2263--2276},
  year = {2024},
  doi = {10.1093/mnras/stae2164},
}

@article{desdust2025,
  author = {Grayling, M. and Popovic, B.},
  title = {{BayeSN and SALT: a comparison of dust inference across SN Ia light-curve models with DES5YR}},
  journal = {Mon. Not. R. Astron. Soc.},
  volume = {542},
  pages = {2060--2073},
  year = {2025},
  doi = {10.1093/mnras/staf1345},
}

@article{karchev2026cigars,
  author = {Karchev, Konstantin and Trotta, Roberto and Jim{\'e}nez, Ra{\'u}l},
  title = {{CIGaRS I: combined simulation-based inference from {Type Ia} supernovae and host photometry}},
  journal = {Nat. Astron.},
  volume = {10},
  pages = {1057--1072},
  year = {2026},
  doi = {10.1038/s41550-026-02842-5},
}

@article{dhawan2018,
  author = {Dhawan, S. and Jha, S. W. and Leibundgut, B.},
  title = {{Measuring the Hubble constant with {Type Ia} supernovae as near-infrared standard candles}},
  journal = {Astron. Astrophys.},
  volume = {609},
  pages = {A72},
  year = {2018},
  doi = {10.1051/0004-6361/201731501},
}

@article{burns2018,
  author = {Burns, C. R. and others},
  title = {{The Carnegie Supernova Project: Absolute Calibration and the Hubble Constant}},
  journal = {Astrophys. J.},
  volume = {869},
  pages = {56},
  year = {2018},
  doi = {10.3847/1538-4357/aae51c},
}

@article{galbany2023,
  author = {Galbany, Llu{\'i}s and others},
  title = {{An updated measurement of the Hubble constant from near-infrared observations of {Type Ia} supernovae}},
  journal = {Astron. Astrophys.},
  volume = {679},
  pages = {A95},
  year = {2023},
  doi = {10.1051/0004-6361/202244893},
}

@article{dhawan2023,
  author = {Dhawan, Suhail and Thorp, Stephen and Mandel, Kaisey S. and Ward, Sam M. and Narayan, Gautham and Jha, Saurabh W. and Chant, Thaisen},
  title = {{A BayeSN distance ladder: $H_0$ from a consistent modelling of {Type Ia} supernovae from the optical to the near-infrared}},
  journal = {Mon. Not. R. Astron. Soc.},
  volume = {524},
  pages = {235--244},
  year = {2023},
  doi = {10.1093/mnras/stad1590},
}

@article{uddin2024,
  author = {Uddin, Syed A. and others},
  title = {{Carnegie Supernova Project I and II: Measurements of $H_0$ Using Cepheid, Tip of the Red Giant Branch, and Surface Brightness Fluctuation Distance Calibration to {Type Ia} Supernovae}},
  journal = {Astrophys. J.},
  volume = {970},
  pages = {72},
  year = {2024},
  doi = {10.3847/1538-4357/ad3e63},
}

@article{thorp2024raisin,
  author = {Thorp, Stephen and Mandel, Kaisey S and Jones, David O and Kirshner, Robert P and Challis, Peter M},
  title = {{Using rest-frame optical and NIR data from the RAISIN survey to explore the redshift evolution of dust laws in SN Ia host galaxies}},
  journal = {Mon. Not. R. Astron. Soc.},
  volume = {530},
  pages = {4016--4031},
  year = {2024},
  doi = {10.1093/mnras/stae1111},
}

@article{burns2014colors,
  author = {Burns, C. R. and Stritzinger, M. and Phillips, M. M. and Hsiao, E. Y. and Contreras, C. and Persson, S. E. and others},
  title = {{The Carnegie Supernova Project: Intrinsic Colors of {Type Ia} Supernovae}},
  journal = {Astrophys. J.},
  volume = {789},
  pages = {32},
  year = {2014},
  doi = {10.1088/0004-637X/789/1/32},
}

@article{friedman2015,
  author = {Friedman, Andrew S. and others},
  title = {{CfAIR2: Near-infrared Light Curves of 94 {Type Ia} Supernovae}},
  journal = {Astrophys. J. Suppl. Ser.},
  volume = {220},
  pages = {9},
  year = {2015},
  doi = {10.1088/0067-0049/220/1/9},
}

@article{riess2000,
  author = {Riess, A. G. and others},
  title = {{Tests of the Accelerating Universe with Near-Infrared Observations of a High-Redshift {Type Ia} Supernova}},
  journal = {Astrophys. J.},
  volume = {536},
  pages = {62--67},
  year = {2000},
  doi = {10.1086/308939},
}

@article{bulla2018,
  author = {Bulla, M and Goobar, A and Dhawan, S},
  title = {{Shedding light on the {Type Ia} supernova extinction puzzle: dust location found}},
  journal = {Mon. Not. R. Astron. Soc.},
  volume = {479},
  pages = {3663--3674},
  year = {2018},
  doi = {10.1093/mnras/sty1619},
}

@article{riello2005,
  author = {Riello, M. and Patat, F.},
  title = {{Extinction correction for {Type Ia} supernova rates -- I. The model}},
  journal = {Mon. Not. R. Astron. Soc.},
  volume = {362},
  pages = {671--680},
  year = {2005},
  doi = {10.1111/j.1365-2966.2005.09348.x},
}

@article{perley2020,
  author = {Perley, Daniel A. and others},
  title = {{The Zwicky Transient Facility Bright Transient Survey. II. A Public Statistical Sample for Exploring Supernova Demographics}},
  journal = {Astrophys. J.},
  volume = {904},
  pages = {35},
  year = {2020},
  doi = {10.3847/1538-4357/abbd98},
}

@misc{cats150astro2025,
  author = {Das, Kaustav K. and others},
  title = {{ZTF Complete Astronomical Transient Survey within 150 Mpc (CATS150)}},
  year = {2025},
  howpublished = {Transient Name Server AstroNote 2025-64},
  url = {https://www.wis-tns.org/astronotes/astronote/2025-64},
}

@article{xilouris1999disk,
  author = {Xilouris, E. M. and Byun, Y. I. and Kylafis, N. D. and Paleologou, E. V. and Papamastorakis, J.},
  title = {{Are spiral galaxies optically thin or thick?}},
  journal = {Astron. Astrophys.},
  volume = {344},
  pages = {868--878},
  year = {1999},
  url = {https://ui.adsabs.harvard.edu/abs/1999A%26A...344..868X},
}

@article{holwerda2015disk,
  author = {Holwerda, B. W. and Reynolds, A. and Smith, M. and Kraan-Korteweg, R. C.},
  title = {{SN Ia host galaxy properties and the dust extinction distribution}},
  journal = {Mon. Not. R. Astron. Soc.},
  volume = {446},
  pages = {3768--3775},
  year = {2015},
  doi = {10.1093/mnras/stu2345},
}

@article{duarte2026,
  author = {Duarte, J. and Gonz{\'{a}}lez-Gait{\'{a}}n, S. and Mour{\~{a}}o, A. M. and Santos, R. P. and Wojtak, R.},
  title = {{Examining extinction distributions for {Type Ia} supernovae in simulated 3D galaxies}},
  journal = {Astron. Astrophys.},
  volume = {713},
  pages = {A244},
  year = {2026},
  doi = {10.1051/0004-6361/202661060},
}

@article{cook2023ned,
  author = {Cook, D. O. and Mazzarella, J. M. and Helou, G. and others},
  title = {{Completeness of the NASA/IPAC Extragalactic Database (NED) Local Volume Sample}},
  journal = {Astrophys. J. Suppl. Ser.},
  volume = {268},
  pages = {14},
  year = {2023},
  doi = {10.3847/1538-4365/acdd06},
}

@misc{ned2026lvs,
  author = {{NASA/IPAC Extragalactic Database (NED)}},
  title = {{NED Local Volume Sample (NED-LVS)}},
  howpublished = {{[Dataset], IPAC}},
  year = {2023},
  note = {{April} 24, 2026 release},
  doi = {10.26132/NED8},
}

@article{cepheid2026,
  author = {Skowron, D. M. and Fouesneau, M. and Drimmel, R. and Khanna, S.},
  title = {{The Effect of a Nonuniversal Extinction Curve on the Wesenheit Function and Cepheid Distances}},
  journal = {Astrophys. J. Lett.},
  volume = {998},
  pages = {L9},
  year = {2026},
  doi = {10.3847/2041-8213/ae3a79},
}

@article{edenhofer2024,
  author = {Edenhofer, Gordian and Zucker, Catherine and Frank, Philipp and Saydjari, Andrew K. and Speagle, Joshua S. and Finkbeiner, Douglas and En{\ss}lin, Torsten A.},
  title = {A parsec-scale {Galactic} {3D} dust map out to 1.25 kpc from the {Sun}},
  journal = {Astron. Astrophys.},
  volume = {685},
  pages = {A82},
  year = {2024},
  doi = {10.1051/0004-6361/202347628},
}

@article{wright2010wise,
  author = {Wright, E. L. and Eisenhardt, P. R. M. and Mainzer, A. K. and others},
  title = {The {Wide-field Infrared Survey Explorer} ({WISE}): Mission Description and Initial On-orbit Performance},
  journal = {Astron. J.},
  volume = {140},
  pages = {1868--1881},
  year = {2010},
  doi = {10.1088/0004-6256/140/6/1868},
}

@article{lang2014unwise,
  author = {Lang, Dustin},
  title = {{unWISE}: Unblurred Coadds of the {WISE} Imaging},
  journal = {Astron. J.},
  volume = {147},
  pages = {108},
  year = {2014},
  doi = {10.1088/0004-6256/147/5/108},
}

@article{cluver2025,
  author = {Cluver, M. E. and Jarrett, T. H. and Dale, D. A. and others},
  title = {The {S$^{4}$G--WISE} View of Global Star Formation in the Nearby Universe},
  journal = {Astrophys. J.},
  year = {2025},
  volume = {979},
  pages = {18},
  doi = {10.3847/1538-4357/ad891b},
}

@article{dr2ztf,
  author = {Rigault, Micka{\"e}l and others},
  title = {{ZTF SN Ia DR2: Overview}},
  journal = {Astron. Astrophys.},
  volume = {694},
  pages = {A1},
  year = {2025},
  doi = {10.1051/0004-6361/202450388},
}

@article{martins2026,
  author = {Martins, Gon{\c{c}}alo and Gonz{\'{a}}lez-Gait{\'{a}}n, Santiago and Duarte, Jo{\~{a}}o and Mour{\~{a}}o, Ana M.},
  title = {{On the impact of the supernova subsamples in reducing the Hubble tension}},
  journal = {J. Cosmol. Astropart. Phys.},
  volume = {2026},
  pages = {089},
  year = {2026},
  doi = {10.1088/1475-7516/2026/09/089},
  number = {09},
}

@article{newman2026early,
  author = {Newman, Max J. B. and Larison, Conor and Jha, Saurabh W. and McQuinn, Kristen B. W. and Skillman, Evan D. and others},
  title = {{Tip of the Red Giant Branch Distances to NGC 1316, NGC 1380, NGC 1404, and NGC 4457: A Pilot Study of a Parallel Distance Ladder Using {Type Ia} Supernovae in Early-type Host Galaxies}},
  journal = {Astrophys. J.},
  volume = {1006},
  pages = {178},
  year = {2026},
  doi = {10.3847/1538-4357/ae8090},
}

@article{kessler2017,
  author = {Kessler, R. and Scolnic, D.},
  title = {{Correcting {Type Ia} Supernova Distances for Selection Biases and Contamination in Photometrically Identified Samples}},
  journal = {Astrophys. J.},
  volume = {836},
  pages = {56},
  year = {2017},
  doi = {10.3847/1538-4357/836/1/56},
}

@article{vincenziselection,
  author = {Vincenzi, M. and Brout, D. and Armstrong, P. and Popovic, B. and Taylor, G. and others},
  title = {{The Dark Energy Survey Supernova Program: Cosmological Analysis and Systematic Uncertainties}},
  journal = {Astrophys. J.},
  volume = {975},
  pages = {86},
  year = {2024},
  doi = {10.3847/1538-4357/ad5e6c},
}

@article{amenouche2025,
  author = {Amenouche, M. and Rosnet, P. and Smith, M. and Rigault, M. and Aubert, M. and others},
  title = {{ZTF SN Ia DR2: Simulations and volume-limited sample}},
  journal = {Astron. Astrophys.},
  volume = {694},
  pages = {A3},
  year = {2025},
  doi = {10.1051/0004-6361/202452134},
}

@misc{grayling2026crosscal,
  author = {Grayling, M. and Popovic, B. and Ginolin, M. and Do, A. and Mandel, K. S.},
  title = {{BayeSN $\times$ Dovekie: Joint Photometric Cross-calibration and SED Modelling of {Type Ia} Supernovae}},
  year = {2026},
  eprint = {2606.19429},
  archivePrefix = {arXiv},
  primaryClass = {astro-ph.CO},
  url = {https://arxiv.org/abs/2606.19429},
}

@article{terwel2026reddening,
  author = {Terwel, Jacco H. and Maguire, Kate and O'Donnell, Cillian and Pursiainen, Miika and Casasbuenas, Alba and others},
  title = {{An analysis of the {Type Ia} SN 2024gy and a comparison of different host extinction estimation techniques}},
  journal = {Astron. Astrophys.},
  volume = {712},
  pages = {A173},
  year = {2026},
  doi = {10.1051/0004-6361/202659568},
}

@article{fitzpatrick1999,
  author = {Fitzpatrick, Edward L.},
  title = {{Correcting for the Effects of Interstellar Extinction}},
  journal = {Publ. Astron. Soc. Pac.},
  volume = {111},
  pages = {63--75},
  year = {1999},
  doi = {10.1086/316293},
}

@article{hsiao2007,
  author = {Hsiao, E. Y. and Conley, A. and Howell, D. A. and Sullivan, M. and Pritchet, C. J. and Carlberg, R. G. and Nugent, P. E. and Phillips, M. M.},
  title = {{K-Corrections and Spectral Templates of {Type Ia} Supernovae}},
  journal = {Astrophys. J.},
  volume = {663},
  pages = {1187--1200},
  year = {2007},
  doi = {10.1086/518232},
}

@misc{pantheonrelease,
  author = {{Pantheon+ and SH0ES teams}},
  title = {{Pantheon+ and SH0ES Data Release}},
  howpublished = {{[Dataset], GitHub}},
  year = {2022},
  url = {https://github.com/PantheonPlusSH0ES/DataRelease},
}

@misc{cats150data,
  author = {{CATS150 team}},
  title = {{CATS150 sources}},
  howpublished = {{[Dataset], Caltech}},
  year = {2025},
  url = {https://cats150.caltech.edu/sources},
}

@misc{unwisedata,
  author = {Lang, Dustin},
  title = {{unWISE unblurred coadds of the WISE imaging}},
  howpublished = {{[Dataset], unWISE}},
  year = {2014},
  url = {https://unwise.me/data/allwise/},
}

@misc{allwiseatlas,
  author = {{WISE team}},
  title = {{AllWISE Atlas (L3a) Coadd Images}},
  howpublished = {{[Dataset], IPAC}},
  year = {2020},
  doi = {10.26131/IRSA153},
}

@misc{ztfsniadata,
  author = {{ZTF Cosmology Science Working Group}},
  title = {{ZTF SN Ia DR2}},
  howpublished = {{[Dataset], ZTF}},
  year = {2025},
  url = {https://ztfcosmo.in2p3.fr/},
}

@article{gall2026blue,
  author = {Gall, C. and Izzo, L. and Wojtak, R. and Hjorth, J.},
  title = {{The Hubble Constant from Blue Type Ia Supernovae}},
  journal = {Astrophys. J.},
  volume = {1001},
  pages = {233},
  year = {2026},
  doi = {10.3847/1538-4357/ae52f4},
}

@article{murakami2026ngc5584,
  author = {Murakami, Y. S. and Riess, A. G. and Ferguson, H. C. and Filippenko, A. V. and Brink, T. G. and Zheng, W. and Scolnic, D. M.},
  title = {{The Extinction Law in Type Ia Supernovae Hosts from Background Galaxy Measurements: Toward a 1\% Determination of $H_0$}},
  journal = {Astrophys. J.},
  volume = {1005},
  pages = {31},
  year = {2026},
  doi = {10.3847/1538-4357/ae224f},
}

@article{hallgren2026reddening,
  author = {Hallgren, L. and Wojtak, R. and Hjorth, J. and Steinhardt, C. L.},
  title = {{Diverse reddening distributions in sight lines for type Ia supernovae}},
  journal = {Astron. Astrophys.},
  volume = {706},
  pages = {A129},
  year = {2026},
  doi = {10.1051/0004-6361/202555686},
}

@article{siebenmorgen2025gray,
  author = {Siebenmorgen, R. and Heymann, F. and Chini, R.},
  title = {{Luminosity Distance and Extinction by Submicrometer-sized Grains}},
  journal = {Astrophys. J. Lett.},
  volume = {979},
  pages = {L45},
  year = {2025},
  doi = {10.3847/2041-8213/ada894},
}

@article{popovic2025ztfdust,
  author = {Popovic, B. and others},
  title = {{ZTF SN Ia DR2: Evidence of changing dust distribution with redshift using type Ia supernovae}},
  journal = {Astron. Astrophys.},
  volume = {694},
  pages = {A5},
  year = {2025},
  doi = {10.1051/0004-6361/202450391},
}

@article{reid2019maser,
  author = {Reid, M. J. and Pesce, D. W. and Riess, A. G.},
  title = {{An Improved Distance to NGC 4258 and Its Implications for the Hubble Constant}},
  journal = {Astrophys. J. Lett.},
  volume = {886},
  pages = {L27},
  year = {2019},
  doi = {10.3847/2041-8213/ab552d},
}

@article{riess2009optical,
  author = {Riess, A. G. and others},
  title = {{Cepheid Calibrations of Modern Type Ia Supernovae: Implications for the Hubble Constant}},
  journal = {Astrophys. J. Suppl. Ser.},
  volume = {183},
  pages = {109--141},
  year = {2009},
  doi = {10.1088/0067-0049/183/1/109},
}

@article{krisciunas2017csp,
  author = {Krisciunas, K. and others},
  title = {{The Carnegie Supernova Project. I. Third Photometry Data Release of Low-redshift Type Ia Supernovae and Other White Dwarf Explosions}},
  journal = {Astron. J.},
  volume = {154},
  pages = {211},
  year = {2017},
  doi = {10.3847/1538-3881/aa8df0},
}

@article{laordraine1993,
  author = {Laor, A. and Draine, B. T.},
  title = {{Spectroscopic Constraints on the Properties of Dust in Active Galactic Nuclei}},
  journal = {Astrophys. J.},
  volume = {402},
  pages = {441},
  year = {1993},
  doi = {10.1086/172149},
}

@article{draine2003dielectric,
  author = {Draine, B. T.},
  title = {{Scattering by Interstellar Dust Grains. II. X-Rays}},
  journal = {Astrophys. J.},
  volume = {598},
  pages = {1026--1037},
  year = {2003},
  doi = {10.1086/379123},
}

@article{gaiamission2016,
  author = {{Gaia Collaboration}},
  title = {{The Gaia mission}},
  journal = {Astron. Astrophys.},
  volume = {595},
  pages = {A1},
  year = {2016},
  doi = {10.1051/0004-6361/201629272},
}

@article{gaiadr32023,
  author = {{Gaia Collaboration}},
  title = {{Gaia Data Release 3: Summary of the content and survey properties}},
  journal = {Astron. Astrophys.},
  volume = {674},
  pages = {A1},
  year = {2023},
  doi = {10.1051/0004-6361/202243940},
}

@article{roming2005uvot,
  author = {Roming, P. W. A. and others},
  title = {{The Swift Ultra-Violet/Optical Telescope}},
  journal = {Space Sci. Rev.},
  volume = {120},
  pages = {95--142},
  year = {2005},
  doi = {10.1007/s11214-005-5095-4},
}

@article{burns2011snoopy,
  author = {Burns, C. R. and others},
  title = {{The Carnegie Supernova Project: Light-curve Fitting with SNooPy}},
  journal = {Astron. J.},
  volume = {141},
  pages = {19},
  year = {2011},
  doi = {10.1088/0004-6256/141/1/19},
}

@article{kessler2009snana,
  author = {Kessler, R. and others},
  title = {{SNANA: A Public Software Package for Supernova Analysis}},
  journal = {Publ. Astron. Soc. Pac.},
  volume = {121},
  pages = {1028--1035},
  year = {2009},
  doi = {10.1086/605984},
}

@misc{residualextinction,
  author = {{Z.-H. Zhou}},
  title = {{Residual extinction and the local distance ladder}},
  howpublished = {{[Software and data], version 1.0.0, GitHub, {\urlstyle{same}\url{https://github.com/zhouzhihuan858508/residual-extinction/tree/main/residual-extinction}}}},
  year = {2026},
  url = {https://github.com/zhouzhihuan858508/residual-extinction/tree/main/residual-extinction},
}
\end{document}